\documentclass[preprint,12pt]{elsarticle}

\usepackage{graphicx}
\usepackage{amsmath, amssymb, amsthm, bm, physics, amsopn}
\ifcsname lemma\endcsname\else\newtheorem{lemma}{Lemma}\fi
\usepackage{hyperref}
\usepackage{multirow}

\usepackage{todonotes}
\usepackage{cleveref}
\usepackage[section]{placeins}
\usepackage{float}

\newif\ifcpc
\cpcfalse

\crefname{equation}{Eq.}{Eqs.}   % always apply uppercase version
\Crefname{equation}{Eq.}{Eqs.}   % capitalized version
\crefname{appendix}{}{}          % \thesection already prints "Appendix X" past \appendix
\Crefname{appendix}{}{}
\crefname{section}{section}{sections}
\Crefname{section}{Section}{Sections}

\newcommand{\matr}[1]{\mathbf{#1}}

\newcounter{bla}
 {\end{list}}

\journal{Computer Physics Communications}

\begin{document}

\begin{frontmatter}

%% Title, authors and addresses

%% use the tnoteref command within \title for footnotes;
%% use the tnotetext command for the associated footnote;
%% use the fnref command within \author or \address for footnotes;
%% use the fntext command for the associated footnote;
%% use the corref command within \author for corresponding author footnotes;
%% use the cortext command for the associated footnote;
%% use the ead command for the email address,
%% and the form \ead[url] for the home page:
%%
%% \title{Title\tnoteref{label1}}
%% \tnotetext[label1]{}
%% \author{Name\corref{cor1}\fnref{label2}}
%% \ead{email address}
%% \ead[url]{home page}
%% \fntext[label2]{}
%% \cortext[cor1]{}
%% \address{Address\fnref{label3}}
%% \fntext[label3]{}

\title{SymDCT: Symbolic diffusion-tensor computation from atomic-scale jump kinetics in anisotropic crystals}
\author[a]{P. Vladimirov\corref{author}}
\address[a]{Institute for Applied Materials -- Applied Materials Physics (IAM-AWP), Karlsruhe Institute of Technology, 76131 Karlsruhe, Germany}

%% use optional labels to link authors explicitly to addresses:
%% \author[label1,label2]{<author name>}
%% \address[label1]{<address>}
%% \address[label2]{<address>}

\cortext[author] {Corresponding author.\\\textit{E-mail address:} pavel.vladimirov@kit.edu}

\begin{abstract}
%% Text of abstract
	Diffusion in non-Bravais lattices with multiple jump frequencies requires a
	treatment that accounts explicitly for the correlations between successive
	atomic jumps. The master equation framework provides such a treatment. It has long been known that the diffusion coefficient is encoded in one
	eigenvalue of the transition-rate matrix, the one that vanishes in the
	long-wavelength limit. Several previous works have proposed general
	equations for this eigenvalue and derived diffusion coefficients, but these
	equations can be solved analytically only for specific, mostly
	low-dimensional examples.
	Beyond such simple cases, they must instead be solved numerically, either by
	diagonalizing the same transition-rate matrix or by running kinetic
	Monte Carlo (kMC) or molecular dynamics (MD) simulations directly.
	Either way, the diffusion coefficient must be recalculated for each set
	of temperature-dependent jump frequencies.
	On the other hand, many applications, such as diffusion in inhomogeneous
	stress, temperature, or concentration fields, can benefit substantially
	from an exact analytical expression instead.

	The approach implemented in this paper was originally proposed by Ishioka
	and Koiwa in 1985.
	It is based on constructing and reducing a transition-rate
	matrix that describes the jump network. Despite its generality, the
	Ishioka–Koiwa approach has seen limited practical
	application over the past four decades.
	This is largely due to the complexity of
	manually constructing the transition-rate matrix and analyzing the
	symmetries of complex jump networks. Some details of their derivation
	were not made explicit, which further limited the application of their
	method.
	\textit{SymDCT} closes this gap by providing the missing graph-theoretic
	interpretation, automating the construction of the transition-rate matrix and the derivation of symbolic expressions for the diffusion-tensor components.

	The Python package \textit{SymDCT} enables the symbolic calculation of
	diffusion tensors for anisotropic crystal lattices containing more than one
	atom per unit cell. The approach separates the topology of the diffusion
	network from the energetic parameters governing the transition rates. The
	symbolic derivation depends only on the connectivity of the jump network and
	the periodicity of the crystal lattice. The atomic coordinates within the unit cell do not enter. The resulting analytical
	expressions therefore describe a class of diffusion networks with the same
	topology and can be reused for different diffusing species or different sets
	of jump frequencies. This is particularly relevant for interstitial
	diffusion, where different impurity species may migrate through identical
	interstitial networks in crystals with the same symmetry.

	The atomic-scale information required for numerical evaluation consists of
	the stable positions of the diffusing species, the solution energy
	associated with each stable site, and the attempt frequency and
	saddle-point energy associated with each jump.
	The corresponding migration energies and transition rates are derived from
	these quantities.
	Although such information is rarely available directly from experiments, it
	can be routinely obtained from atomistic simulations, including molecular
	dynamics with interatomic interaction potentials and density functional
	theory (DFT) calculations.

	This paper describes the theoretical approach and its implementation in
	\textit{SymDCT}.
	It presents several examples in which exact symbolic expressions for
	diffusion tensors are derived from atomic-scale jump networks and used to
	validate the code implementation.
	The analytical form remains open to further analysis, such as a
	simplification, as shown for interstitial hydrogen in Be$_{12}$Ti, or
	perturbation theory.
\end{abstract}


\end{frontmatter}

%%
%% Start line numbering here if you want
%%
% \linenumbers

% All CPiP articles must contain the following
% PROGRAM SUMMARY.

\ifcpc
\newpage
{\textbf{PROGRAM SUMMARY}}
  %Delete as appropriate.

\begin{small}
\noindent
{\em Program Title: SymDCT - Python package for symbolic diffusion-tensor
computation from atomic-scale jump kinetics in anisotropic crystals}
\\
{\em CPC Library link to program files:} (to be added by Technical Editor) \\
{\em Developer's repository link:} \url{https://github.com/vladimirovpv/SymDCT}\\
{\em Archived version:} \url{https://doi.org/10.5281/zenodo.24561389} (version 0.1.2)\\
{\em Code Ocean capsule:} (to be added by Technical Editor)\\
{\em Licensing provisions:} MIT  \\
{\em Programming language:}                             Python; Wolfram Language (optional script)      \\
{\em External routines/libraries:} ASE, pymatgen, spglib, NetworkX, NumPy, SciPy, SymPy, Matplotlib; Wolfram Mathematica (optional, required only for the script \texttt{solve\_dc.wls})\\
{\em Supplementary material:}                                 \\
  % Fill in if necessary, otherwise leave out.
%{\em Journal reference of previous version:}*                  \\
%  %Only required for a New Version summary, otherwise leave out.
%{\em Does the new version supersede the previous version?:}*   \\
%  %Only required for a New Version summary, otherwise leave out.
%{\em Reasons for the new version:*}\\
%  %Only required for a New Version summary, otherwise leave out.
%{\em Summary of revisions:}*\\
%  %Only required for a New Version summary, otherwise leave out.
{\em Nature of problem(approx. 50--250 words):}\\
  %Describe the nature of the problem here. \\
This package implements symbolic calculation of diffusion tensors for
anisotropic non-Bravais crystal lattices with multiple jump frequencies
characterizing the underlying atomic-scale jump kinetics. It helps to resolve
the following problems.

\begin{enumerate}
    \item \textbf{Absence of a simple analytical expression for calculating
    diffusion coefficients.} In contrast to Bravais lattices, there is no simple
    formula for calculating the diffusion coefficient in the case of non-Bravais
    lattices, which contain multiple sites in the basis.
	\item \textbf{Complexity of jump network topology.} As the lattice becomes more complex, the number of jumps increases, making manual handling of the resulting expressions impractical. This is especially relevant
	for the projection step, in which a three-dimensional jump network must be
	mapped to a one-dimensional quotient graph.
    \item \textbf{Transition-rate matrix challenges.} The probability matrix for
    jumps between sites grows combinatorially with the jump network complexity.
    Manual construction and symmetry-based reduction of these matrices are
    error-prone and impractical for large systems.
    \item \textbf{Temperature dependence.} Numerical evaluations with MD or
    kinetic Monte Carlo codes at each temperature are computationally expensive,
    limiting their applications in scenarios with temperature/stress gradients
    or nonlinear Arrhenius behavior.
\end{enumerate}

{\em Solution method(approx. 50--250 words):}\\
  %Describe the method solution here.
The SymDCT code automates the symbolic derivation of diffusion tensors from the
topology of a jump network, following the method proposed by Ishioka and
Koiwa [1]. Crystal structures and jump-site connectivity are
accepted as input, and the derivation depends only on this topology and on the
periodicity of the crystal lattice along the chosen crystallographic direction. The atomic-scale kinetic data governing individual jump rates enter only in the numerical evaluation. The
most significant improvements over the original method stem from the automatic
construction of the transition-rate matrix and its reduction via the symmetries
of the jump network, and, most importantly, from the symbolic computation of the
transition-rate matrix's derivatives.

The package is written in Python and uses SymPy for symbolic calculations.
A Wolfram Language script supplied with the package replaces the SymPy solver for reduced matrices that are too large for it.
This combination yields analytical expressions. The expressions may be lengthy. They are exact and suitable for the numerical evaluation of diffusion coefficients at different
temperatures. Furthermore, these expressions are valid for any crystal with the
same symmetry and for any type of diffusing species, provided that the topology
of the jump network remains unchanged.

The package is designed to be user-friendly, allowing users to input arbitrary
crystal structures (e.g., CIF/POSCAR files), specify jump site connectivity, and
export analytical expressions for diffusion coefficients (DCs) along specified
crystallographic directions for further use or analysis.
The package also includes tools for
numerical evaluation of diffusion coefficients, and visualization of the
temperature dependence of the resulting DCs in the form of an Arrhenius plot.

This approach bypasses lengthy numerical simulations and random-walk
averaging and enables the following.
\begin{itemize}
 \item Direct substitution of atomic-scale kinetic data like vibrational
 frequencies as well as solution and migration energies derived from MD/DFT,
 \item Reuse of analytical expressions for DCs in various materials or types of
 diffusing species with identical jump-network topologies,
 \item Linear-response modeling of external stress and temperature field effects.
\end{itemize}

{\em Additional comments including restrictions and unusual features (approx. 50--250 words):}\\
  %Provide any additional comments here.
Key limitations include inapplicability to systems with near-saturation site
occupancy (nonlinear effects) and computational time and memory constraints
for reduced transition-rate matrices with a large number of distinct jump rates.
   \\

%* Items marked with an asterisk are only required for new versions
%of programs previously published in the CPC Program Library.\\
\end{small}
\fi

%% main text
\ifcpc\else\newpage\fi
\section{Introduction}
\label{sec:Intro}

Diffusion governs the transport of matter in materials subjected to temperature
and stress gradients, charged-particle irradiation, and neutron exposure.
These conditions are directly relevant to materials science, solid-state
physics, and engineering applications. The macroscopic description of
diffusion follows from mass conservation, which is formulated as a continuity
equation in the hydrodynamic limit. Thus, conservation laws yield diffusion equations for particle transport, with the diffusion coefficient (DC)
entering as the central transport quantity.

This paper focuses on solid-state diffusion in
crystalline materials within the lattice-gas model. While
diffusion equations describe the macroscopic
transport of species, the diffusion coefficient is a material-specific quantity
rooted in atomic-scale processes. It reflects mechanisms such as atomic or
vacancy hopping between lattice sites, which are governed by the crystal
structure and the properties of the diffusing species. The diffusion coefficient
is inherently tensorial, capturing direction-dependent variations in diffusion
rates that arise from the anisotropy of the crystal lattice and the underlying
atomic interactions.

Diffusion coefficients are typically obtained from macroscopic measurements of
concentration profiles averaged over many crystal grains of varying orientation.
These coefficients may include contributions from fast diffusion paths such as
grain boundaries, or from traps that retard tracer diffusion.
The resulting \textit{apparent} diffusion coefficient reflects the overall
concentration evolution and may conceal the underlying atomic-scale mechanisms.

In contrast to the apparent DC obtained experimentally, atomistic simulations,
whether based directly on density functional theory (DFT) or on molecular
dynamics (MD), model diffusion within idealized single crystals and can reveal
the true atomic-scale mechanisms underlying the DC (e.g., jump frequencies,
activation energies, and the influence of external factors such as temperature
or stress).
Advances in DFT, together with increased computing power, have made such
atomic-level information increasingly accessible. Recent progress in
machine-learned interatomic potentials fitted to DFT data has allowed for the
study of atomic-scale diffusion mechanisms with near-quantum-mechanical
accuracy.

However, the resulting atomic-scale data cannot be used
directly in macroscopic diffusion equations, since most crystals are non-Bravais
lattices containing multiple atoms per unit cell. This creates a complex
jump network with multiple jump frequencies, for which there is no simple
analytical expression for the diffusion coefficient.

The atomic-scale kinetic data can be fed directly into atomistic kinetic Monte
Carlo (akMC) simulations to estimate DC numerically. However, the full simulation
must be rerun at every temperature, and extending this approach to external
stress is generally computationally prohibitive. The same holds for molecular dynamics (MD), which can provide DC estimates but requires even more computer resources than akMC methods.

Conversely, higher-scale models such as object kinetic Monte Carlo and cluster
dynamics equations, as well as continuum-scale approaches like finite-element or
phase-field simulations, require DCs as closed-form functions of temperature and
external conditions.
This paper bridges the gap through coarse-graining or homogenization so that
atomic-scale kinetic data directly yield an efficiently evaluable analytical
expression for the DC as a function of temperature.

The paper introduces the SymDCT Python package for computing diffusion tensors
symbolically from atomic-scale jump kinetics in anisotropic crystals with
multiple jump frequencies.
This method is an extension of the one originally proposed by Ishioka and
Koiwa~\cite{ishioka85}.
This approach separates the topology of the jump network from the energetic
parameters that govern individual transition rates.
Consequently, the resulting symbolic diffusion tensor can be evaluated as an
explicit function of temperature and can be reused across materials or diffusing
species that share the same jump-network topology.
A related approach based on the characteristic polynomial of the same matrix was developed by Koza~\cite{koza1999}.

Ishioka and Koiwa also proposed an elegant procedure for the reduction
of a three-dimensional diffusion problem to one-dimensional.
This reduction is physically well grounded in real space. Its meaning in reciprocal space was left implicit, without an explanation of what graph nodes and edges represent. This paper supplies that missing graph-theoretic interpretation and automates the resulting construction, so only real-space atomic
coordinates need to be supplied by the user.

The present approach builds directly on and departs from a specific line of
prior work.
\Cref{sec:related-work} reviews this lineage before
introducing the theoretical background of the method, including the
derivation of the diffusion coefficient tensor and the construction of the
transition-rate matrix in \cref{sec:Background}.
Then, the implementation of the package, its structure and usability are
described in \cref{sec:Implementation}.
Finally, several examples of diffusion coefficient calculations using the
package are presented in \cref{sec:code-validation} to demonstrate its
capabilities and limitations.

\section{Previous approaches for deriving diffusion tensors from jump kinetics}
\label{sec:related-work}
The diffusion tensors for non-Bravais lattices have been derived several
times by different methods.
Several of these methods use the analytical properties of the eigenvalue of
the Fourier-transformed transition-rate matrix that tends to zero in the
long-wavelength limit, $\vb k = \vb 0$.

Kutner and Sosnowska~\cite{kutner1977} laid essential groundwork for this
line of development.
In a pair of 1977 papers, they introduced a multi-sublattice jump-diffusion
model, extending single-sublattice hopping descriptions to a master-equation
treatment of correlated jumps between distinct interstitial sublattices of a
non-Bravais lattice~\cite{kutner1977}.
They applied it to interpret the quasi-elastic neutron-scattering line shape
of hydrogen jumping between adjacent and second-nearest-neighbor tetrahedral
interstitial sites in niobium~\cite{kutner1977b}.
This established both the master-equation formulation for diffusion across
multiple inequivalent sublattices and its link to an experimentally measurable
spectral observable.
Ishioka and Koiwa~\cite{ishioka85} followed in 1985.
They introduced the matrix $\matr{A}(\vb k)$ and derived a determinant
identity that expresses the diffusion tensor through its $\vb k \to \vb 0$
expansion.

In their 1987 review, Haus and Kehr~\cite{haus1987263} diagonalized the same
type of matrix explicitly for a physically important case, the six-sublattice
BCC tetrahedral interstitial lattice, obtaining closed-form eigenvalues along
high-symmetry directions and using them to model the quasi-elastic neutron
scattering line shape.

Braun and Sholl (1998)~\cite{Braun1998} started from a lattice Green
function and generalized the construction to an arbitrary number of jump
frequencies.
They derived closed-form perturbative expressions for the diffusion tensor in
the hydrodynamic limit, which are valid for any lattice.
They also introduced an extension of the method to non-Markovian jump
processes with memory effects.

Koza (1999)~\cite{koza1999} developed a method for the drift velocity and the
diffusion tensor in arbitrary periodic systems.
The approach is similar to the one of Ishioka and Koiwa and is based on the
eigenvalue of the Fourier-transformed transition-rate matrix that vanishes at
$\vb k=\vb 0$.
The method does not use detailed balance.
Differentiating the characteristic polynomial of $\matr A(\vb k)$ gives the
drift velocity and the diffusion tensor through the three lowest coefficients
of the polynomial and their derivatives at $\vb k=\vb 0$.
The advantage of this method is that intermediate quantities, such as the
stationary distribution or auxiliary vectors, do not have to be calculated.
The examples include a particle in a sawtooth potential of arbitrary period and
two interacting particles on a ring.

Together, the works of Ishioka and Koiwa, Haus and Kehr, and Braun and Sholl
developed this matrix formulation and led to general closed-form expressions
for arbitrary lattices.

A second line of work reaches related results using different methods.
In their 1979 two-part study, Landman and Shlesinger~
\cite{landman1979a,landman1979b} built a general continuous-time random-walk
formalism with internal states.
Their route to it differs technically from the k-space rate-matrix approach
above: starting from a Chapman-Kolmogorov integral equation for the
site-occupation probabilities, they pass through a generating-function
representation before introducing the waiting-time density function
characteristic of continuous-time random walks.
The resulting formalism is nevertheless closely related to the other approaches
discussed here.
They obtained closed-form expressions for scattering line shapes, moments, and
state-occupation probabilities across ideal and defective lattices through
direct matrix inversion.
This single theoretical framework, able to predict the observables probed by
several distinct experimental techniques (field-ion microscopy, tracer
diffusion, quasi-elastic scattering, and Mössbauer spectroscopy), remains
the theoretical basis for interpreting these experiments.

Sasom and Hengpunya (2026)~\cite{sasom2026} developed a spectral framework for continuous-time random walks on quasi-one-dimensional lattices with a finite internal network in each unit cell.
Every passage along the structure axis goes through a set of major sites that connect neighboring unit cells, so the visits to this set form a renewal process.
The dynamics reduces to a finite transition matrix on the major sites, and the Fourier--Laplace transform of the propagator is expressed through its eigenvalues.
The drift velocity and the diffusion coefficient follow from the first and second derivatives of the dominant eigenvalue at $\vb k=\vb 0$, as in the eigenvalue approaches described above.
The waiting-time distribution enters through the Montroll--Weiss relation~\cite{montroll1965}, so that heavy-tailed waiting times change the scaling exponents while the lattice geometry determines the transport coefficients.
The jumps are limited to neighboring unit cells along a single axis, and the closed-form results were obtained for ladder and cylindrical lattices.

Chapman and Shabala (2017)~\cite{chapman2017} derived the effective drift and
diffusion coefficients of a random walk on a periodic lattice by the method of
multiple scales.
The fast scale is the index of the basis site within the unit cell.
The slow scale is the continuous position of the unit cell.
The expansion works directly with the master equation and uses neither
Laplace nor Fourier transforms.
At leading order, the probability distribution on the fast scale aligns with
the stationary distribution, which is the null vector of the transition matrix.
The solvability conditions of the next orders, obtained from the Fredholm
alternative, give the drift and the diffusion matrix.
The general result covers unit cells with an arbitrary number of basis sites
in one and two dimensions, including non-rectangular cells and an irreducible
transition matrix of arbitrary rates.
Closed-form expressions were obtained for rates that depend only on the source
site and for selected cases of rates that depend on the destination site.
In general, the result requires the solution of linear systems for auxiliary
vectors.
Monte Carlo simulations of the random walk confirmed the predictions.
The authors described their result as in some sense equivalent to the
Fourier-space approach, with a more straightforward calculation.
The expansion in the small parameter $\epsilon$ corresponds to the
long-wavelength expansion in $\vb k$ used here.
More recent methods address the wider transport-coefficient problem by
substantially different means.

Trinkle's variational principle (2018)~\cite{trinkle2018} unified the kinetic
Monte Carlo, Green's function, and self-consistent mean-field approaches in
one variational formulation.
A 2024 extension~\cite{chattopadhyay2024} decomposed the diffusivity into
contributions of individual transitions, called kinosons, and obtained the
optimized displacements of the states by machine learning.
The method was applied to vacancy diffusion in the Cantor high-entropy alloy.
Self-consistent mean-field theory combined with density functional theory
(DFT)-computed rates (Messina et al., 2014)~\cite{messina2014} produced the
first converged Onsager matrices for several body-centered cubic (bcc) iron-X
alloys.
This resolved previously contradictory predictions from multifrequency models.

Swinburne and Pérez (2020)~\cite{swinburne2020} built a fully automated
pipeline that discovers rates using massively parallel kinetic Monte Carlo.
The pipeline integrates a symmetry-compressed Markov model analytically into a
diffusion tensor with a rigorous convergence bound.
It serves high-throughput calculations of defect transport.

Each of these recent methods returns a numerical result for one set of
conditions, such as a temperature, a composition or a sampled rate catalog.
Evaluating the result under other conditions requires repeating the
calculation.

SymDCT evaluates the diffusion tensor analytically as a function of the individual jump rates.
The reduction of the transition-rate matrix by crystal symmetry and the determinant formula yield a closed-form expression for arbitrary lattices and arbitrary transport directions.
Evaluating the result under other conditions then requires only the substitution of new rates.

The computer-aided symbolic derivation of the diffusion tensor presented in
this paper builds directly on the Ishioka-Koiwa approach.
\Cref{sec:Background} presents this approach in detail, filling
gaps in the original treatment by references or more rigorous
derivations.

\section{Theoretical background}
\label{sec:Background}
\subsection{Master equation for diffusion}
The lattice-gas model is the most widely used approach for describing the
diffusion process.
It assumes that the diffusing species (such as atoms or vacancies) occupy a
fixed lattice of interconnected sites, between which the diffusing particles can jump
with different probabilities.
The lattice is rigid, with all lattice vibrations absorbed into the
hopping rate prefactors.
These rates follow an Arrhenius-type dependence on migration energies.
The set of sites does not have to correspond to the underlying crystal lattice
(matrix).
For example, it can be a set of interstitial positions within this lattice,
as in the case of interstitial diffusion of a native or foreign atom.
This interconnected set of sites is referred to as a \textit{jump network}
for the remainder of this paper.

For Bravais lattices (i.e., lattices with a single site per unit cell) and in
the absence of correlations, the diffusion coefficient is given by the familiar
random-walk result
\begin{equation}
    D_{ij} = \frac{1}{2} \sum_{\vb{h}} h_i h_j W(\vb{h}) \,,
    \label{eq:DC_Bravais}
\end{equation}
where $h_i$ are the Cartesian components of the jump vector $\vb{h}$ and
$W(\vb{h})$ is the transition rate for the jump along vector
$\vb{h}$~\cite{allnatt1993atomic}; the summation runs over all possible
jumps $\vb{h}$.

Correlations are always present for several basis
sites~\cite{Braun1998}. The diffusion coefficient of a non-Bravais lattice
therefore cannot be expressed by an equation as simple as~\cref{eq:DC_Bravais}.

Consider a non-Bravais lattice comprising multiple sites per unit cell,
a set of sites known in crystallography as the basis. Hereafter, these
sites are referred to as basis sites, labeled by Greek indices $\alpha, \beta \in
\{1, \dots, N_s\}$, where $N_s$ is the number of basis sites. The position of
basis site $\alpha$ within unit cell $\vb{l} = (l_1, l_2, l_3)$ is given by
the radius vector
\begin{equation}
    \vb{R}_{\alpha}(\vb{l}) = \vb{r}_{\alpha} + \sum_{i=1}^{3} l_i \vb{a}_i \,,
    \label{eq:site-radius-vector}
\end{equation}
where $\vb{r}_{\alpha}$ is the position of basis site $\alpha$ relative to the
unit-cell origin and $\vb{a}_1, \vb{a}_2, \vb{a}_3$ are the lattice
translation vectors. Each lattice site is therefore uniquely identified by the
pair $(\alpha, \vb{l})$, that is, the basis-site index $\alpha$ and the
three-dimensional unit-cell index $\vb{l}$. The probability of finding the
diffusing particle at site $(\alpha, \vb{l})$ at time $t$ is denoted
by $P_{\alpha}(\vb{l}, t)$.
For a single diffusing particle, $P_\alpha(\vb l,t)$ is a probability, normalized to $\sum_{\alpha,\vb l}P_\alpha(\vb l,t)=1$.
In a dilute ensemble of non-interacting particles, the mean occupation of each site obeys the same linear equation.
$P_\alpha(\vb l,t)$ can therefore also be read as the number of particles at a site or, per unit volume, as a concentration.
The readings differ only in normalization, and all results below hold for each of them.

The displacement vector from a site $(\beta, \vb{l}')$ to a site $(\alpha,
\vb{l})$ defines the jump vector $\vb{h}_{\beta\alpha}(\vb{l}'-\vb{l}) =
\vb{R}_{\alpha}(\vb{l}) - \vb{R}_{\beta}(\vb{l}')$. The associated transition
rate, the probability per unit time of jumping from $(\beta, \vb{l}')$ to
$(\alpha, \vb{l})$, is denoted by $W_{\beta\alpha}(\vb{h}_{\beta\alpha})$. The
first index of $W$ labels the origin basis site, the second the destination.
In transition state theory \cite{Eyring1935}, the jump rate is
calculated according to the Arrhenius law and depends mainly on the height
of the migration barrier to be overcome during the jump.
If the energetic landscape is not symmetric, which is expected when the jump
occurs between basis sites with different local environments, the migration
barrier in one direction differs from that in the opposite one. The
jump rate matrix is therefore generally non-symmetric.

The balance equation describing the evolution of $P_{\alpha}(\vb{l}, t)$,
often called the master equation, reads for non-Bravais lattices
\begin{equation}
    \frac{dP_{\alpha}(\vb{l},t)}{dt} = \sum_{\vb{l}',\beta} \left[
    W_{\beta\alpha}\!\left(\vb{h}_{\beta\alpha}(\vb{l}'-\vb{l})\right)
    P_{\beta}(\vb{l}',t) - W_{\alpha\beta}\!\left(\vb{h}_{\alpha\beta}(\vb{l}-
    \vb{l}')\right) P_{\alpha}(\vb{l},t) \right] \,.
    \label{eq:master}
\end{equation}
The number of equations in the system equals the
number of sites in the lattice:
$N=n_1\times n_2\times n_3\times N_s$, where $n_i$ ($i = 1, 2, 3$) is the
number of cells along the corresponding lattice vector $\vb{a}_i$.
Similarly, the summation on the right-hand side goes over all lattice sites,
except the site $(\alpha, \vb{l})$.
However, the jump rate $W_{\alpha\beta}\!\left(\vb{h}\right)$
is non-zero only for sites connected by existing diffusion jumps, thus
reflecting the \textit{connectivity} of the jump
network.\footnote{Each jump should be confirmed by DFT or static MD
calculations.}

The first (positive) term describes the inflow of diffusing species to site
$(\alpha, \vb{l})$ due
to transitions from every other site $(\beta, \vb{l}')$, while the second
(negative) term is the outflow due to transitions from $(\alpha, \vb{l})$ to
every other site $(\beta, \vb{l}')$.

Due to the translational symmetry of an infinite crystal and the
independence of physical laws from the choice of time origin, the solution
$P_{\alpha}(\vb{l}, t)$ of \cref{eq:master} with initial condition
$P_{\alpha}(\vb{l}, t=0) = \delta_{\alpha\alpha_0} \delta_{\vb{l},\vb{l}_{0}}$
can depend only on the differences $\vb{l} - \vb{l}_0$ and $t -
t_0$~\cite{Kehr2005,Braun1998}.

For lattice-translation-invariant problems, it is convenient to apply the
spatial Fourier transform
\begin{equation}
    \tilde{P}_{\alpha}(\vb{k}, t) = \sum_{\vb{l}} e^{-i \vb{k} \cdot
    \vb{R}_{\alpha}(\vb{l})} P_{\alpha}(\vb{l}, t) \,.
    \label{eq:Fourier}
\end{equation}

In contrast to the original paper~\cite{ishioka85}, a constant phase shift,
$\vb{r}_\alpha$, independent of $l$, is maintained.
This allows the jump vectors to be reconstructed completely.
A change of $\vb r_\alpha$ is a gauge transformation of the Bloch matrix,
which is multiplied from both sides by a diagonal unitary matrix with the elements
$\exp(\pm i\vb k\cdot\delta\vb r_\alpha)$.
The resulting diffusion tensor is gauge invariant, that is independent of the particular choice of
$\vb r_\alpha$ within the unit cell, and is fixed by the jump rates and the
connectivity of the jump network, as shown in
\cref{app:fourier_transform}.
This intracell-position independence has been proved at least twice elsewhere
for the same class of problem, as Lemma~2.2 of Chapman and
Wilmott~\cite{chapman2021} for the homogenized permeability tensor of a
periodic network, and by Trinkle~\cite{trinkle2018} as the invariance
underlying his variational principle for mass transport, under
displacements of the state positions that leave the rate matrix unchanged.

The details of this standard Fourier-transform-to-Bloch-matrix
construction, analogous to that used e.g. by
Kutner and Sosnowska~\cite{kutner1977} and Haus and
Kehr~\cite{haus1987263} for the same class of transition-rate matrix, are given in
\cref{app:fourier_transform}.

The master equation for the Fourier-transformed probabilities
$\tilde{P}_{\alpha}(\vb{k}, t)$ is already a reduced system of $N_s$ coupled
linear
ordinary differential equations (ODEs) for each $\vb{k}$, with the matrix
elements of $\mathbf{A}(\vb{k})$ defined in
\cref{eq:Matrix_A_elements_specific}. It can be written in matrix form
\begin{equation}
    \frac{\partial \mathbf{\tilde{P}}(\vb{k},t)}{\partial t} =
    \mathbf{A}(\vb{k}) \, \mathbf{\tilde{P}}(\vb{k},t)\,.
    \label{eq:master_matrix2}
\end{equation}

A general solution for $\tilde{P}_{\alpha}(\vb{k}, t)$ is
\begin{equation}
	\tilde{P}_{\alpha}(\vb{k}, t) = \sum_{\sigma} p_{\sigma}(\vb{k})\,  e^{-\lambda_{\sigma}(\vb{k})\, t}\,.
	\label{eq:general_solution}
\end{equation}
The eigenvalues of the matrix $\mathbf{A}(\vb{k})$ thus give the relaxation
rates $\lambda_{\sigma}(\vb{k})$ of the system, while the corresponding
eigenvectors $p_{\sigma}(\vb{k})$ give the amplitudes of the relaxation
plane-wave modes.

The Laplace transform is used to convert a system of ODEs into a system of
linear equations
\begin{equation}
   p_{\alpha}(\vb{k}, \lambda) = \int_0^{\infty} dt\; \tilde{P}_{\alpha}(\vb{k}, t) e^{- \lambda t} \quad \mathrm{Re}(\lambda) > 0\,.
\end{equation}

Finally, the system of linear equations

\begin{equation}
		\sum \limits_{\beta=1}^{N_s} 
		\left[
			\lambda \cdot \delta_{\alpha \beta}
			- A_{\alpha \beta}(\vb{k})
		\right]
	\phantom{l} p_{\beta}(\vb{k}, \lambda) = \delta_{\alpha \alpha_0}\,,
    \label{eq:LF}
\end{equation}
where the initial condition $\tilde{P}_{\alpha}(\vb{k}, t=0) = \delta_{\alpha \alpha_0}$ was taken into account.

The secular equation for determination of relaxation rates
$\lambda_{\sigma}(\vb{k})$ reads\footnote{This sign convention
for $\lambda_\sigma(\vb{k})$ is opposite to the more common textbook
convention $\det(\mathbf{A}(\vb{k})-\lambda\mathbf{I})=0$; it is adopted
here to match the convention used by Ishioka and
Koiwa~\cite{ishioka85} (their Eq.~(5)).}

\begin{equation}
   f(\lambda, \vb{k}) = \det(\mathbf{A}(\vb{k}) + \lambda \mathbf{I}) = 0\,,
   \label{eq:secular}
\end{equation}
where $\mathbf{I}$ is $N_s$-dimensional unit matrix.

\subsection{Properties of transition-rate matrix}
\label{subsec:matrix-properties}

Every jump removes a particle from one site and places it on another.
The total number of particles, and with it the total probability, is therefore
conserved.
In \cref{eq:master_matrix2} this conservation appears as an algebraic identity.
By \cref{eq:Matrix_A_elements_specific}, each column of $\mathbf A(\vb 0)$
contains all rates out of one basis site twice: positively, in the gain terms
$w_{\beta\alpha}(\vb 0)$, and negatively, in the escape rate
$w_\beta=\sum_\alpha w_{\beta\alpha}(\vb 0)$ of
\cref{eq:total_outgoing_rate_w_alpha}.
Each column therefore sums to zero,
\begin{equation}
	\mathbf 1^T\mathbf A(\vb 0)=\mathbf 0^T,\qquad\text{i.e.}\quad
	\sum_{\alpha=1}^{N_s} A_{\alpha\beta}(\vb 0)
	=\sum_{\alpha=1}^{N_s} w_{\beta\alpha}(\vb 0)-w_\beta=0\,.
	\label{eq:constraint}
\end{equation}
The row vector $\mathbf 1^T$ is thus a left null vector of $\mathbf A(\vb 0)$:
the rows of $\mathbf A(\vb 0)$ sum to the zero row and are therefore linearly
dependent.
The matrix is singular and has at least one zero eigenvalue, $\lambda_1(\vb
0)=0$.

The right null vector of the same zero eigenvalue is the stationary solution.
In an infinite, or periodic, crystal every unit cell is physically equivalent,
so the equilibrium occupation $P_\alpha(\vb l,t\to\infty)$ depends on the
basis site $\alpha$ alone, not on the unit-cell index $\vb l$, by the same
translational-invariance argument used below \cref{eq:master} for its general
solution, taken to its $t\to\infty$ limit.
Substituting an $\vb l$-independent occupation into the Fourier transform
\cref{eq:Fourier} and using the orthogonality of the discrete Fourier
characters on the $N=n_1n_2n_3$ unit cells,
$\sum_{\vb l}e^{-i\vb k\cdot\sum_i l_i\vb a_i}=N\delta_{\vb k,\vb 0}$, shows
that this stationary distribution is carried entirely by the $\vb k=\vb 0$
component.
Setting $\partial\tilde{\mathbf P}(\vb 0,t)/\partial t=\mathbf 0$ in
\cref{eq:master_matrix2} gives $\mathbf A(\vb 0)\boldsymbol\pi=\mathbf 0$,
where $\boldsymbol\pi$ is the vector of equilibrium occupation probabilities
of the basis sites, $\sum_\alpha\pi_\alpha=1$.
In components,
\begin{equation}
	\sum_{\beta=1}^{N_s}\left(w_{\beta\alpha}(\vb 0)\,\pi_\beta-w_{\alpha\beta}(\vb 0)\,\pi_\alpha\right)=0\,.
\end{equation}
In the stationary state, the inflow to each basis site balances the outflow
from it.
For a connected jump network the zero eigenvalue is simple and $\boldsymbol\pi$
is unique (\cref{app:relaxation-spectrum}).

Stationarity requires only this balance of the sums.
For thermally activated jumps the stronger condition of detailed local balance
holds: each term of the sum vanishes separately,
$w_{\beta\alpha}(\vb 0)\,\pi_\beta=w_{\alpha\beta}(\vb 0)\,\pi_\alpha$
for every pair of basis sites, with $\boldsymbol\pi$ the Boltzmann distribution
over the site free energies (\cref{app:symmetrization}).
This property is used below to bring $\mathbf A(\vb k)$ to a Hermitian form.

Both null vectors are used later in this section to construct the denominator
of the diffusion-tensor formula.

All off-diagonal elements of $\mathbf A$ are non-negative, since they are sums
of transition rates~\cite{mahnke2009physics}.

The zero eigenvalue represents the time-independent term in \cref{eq:general_solution}
corresponding to a stationary solution in the limit of large wavelength
(continuum), while all other eigenvalues describe relaxation processes between
basis sites.

The matrix $\mathbf{A}$ is generally non-symmetric.
Using the detailed-balance relation above, however, it can be brought to a
Hermitian form $\overline{\mathbf A}(\vb k)=\hat\pi^{-1/2}\mathbf
A(\vb k)\hat\pi^{1/2}$ by a similarity transformation with the diagonal
matrix $\hat\pi$ of equilibrium probabilities.
Kutner and Sosnowska~\cite{kutner1977} first used this technique for the same
class of transition-rate matrix in 1977.
Later, exploiting the transition-state-theory rate expression,
Trinkle~\cite{trinkle2016} (see also \cite{haus1987263}) referenced each
jump to the average free energy $(f_\alpha+f_\beta)/2$ of the two sites involved.
The full derivation is given in \cref{app:symmetrization}.

Since a similarity transformation preserves eigenvalues, $\mathbf{A}$ has the
same $N_s$ eigenvalues as its Hermitian counterpart $\overline{\mathbf{A}}$,
all of which are therefore real, although some may coincide.

\subsection{The core of the Ishioka-Koiwa method}
\label{sec:IK_method}

With the properties of the transition-rate matrix established, the derivation of
the macroscopic diffusion tensor from the microscopic master equation now
follows the approach proposed by Ishioka and Koiwa in their seminal 1985
paper~\cite{ishioka85}. It provides an elegant closed-form expression for
the diffusion tensor. Their derivation, however, relies largely on physical
intuition and plausibility arguments and lacks a fully rigorous proof.
Some of the steps they left informal recover results already established by
Kutner and Sosnowska~\cite{kutner1977} and Trinkle~\cite{trinkle2016}, as noted
where they occur.

The following statements were made by Ishioka and Koiwa~\cite{ishioka85}
without proof or references to prior work:
\begin{itemize}
    \item The characteristic equation for the relaxation time
	\cref{eq:secular} has a root with the following dependence on the wave
	vector $\vb{k}$:\footnote{The remainder $O(k^4)$ is verified later in this paper, whereas
	Ishioka and Koiwa~\cite{ishioka85} give $O(k^3)$.}
       \begin{equation}
          \lambda_{1}(\vb{k}) = \sum \limits_{i,j} D_{ij} k_{i} k_{j} + O(k^{4})
          \label{eq:LambdaDij}
       \end{equation}
  \item All other roots of the characteristic equation are strictly positive, even for $\vb k=0$, and represent the rates of local relaxation of probability among the various basis sites.
\end{itemize}

The quadratic $\vb k\to\vb 0$ expansion, which gives rise to the diffusion
coefficients, had in fact already been established eight years earlier by
Kutner and Sosnowska~\cite{kutner1977} for the same class of transition-rate matrix
(see their Eq.~(14)).
They also established the strict positivity of the remaining eigenvalues,
for every $\vb k$, including $\vb k=\vb 0$ (as property 7 of their
Section~3).
This result follows directly from the boundedness of probability.
Since the corresponding modes enter the time dependence as
$\exp(-\lambda_{\sigma} t)$, a negative $\lambda$ would imply exponential
growth.
Strict positivity of the remaining eigenvalues additionally requires a connected
jump network, as discussed below.

Ishioka and Koiwa do not refer to this precursor work.
The local-relaxation interpretation itself is addressed neither by Kutner
and Sosnowska nor by Ishioka and Koiwa~\cite{ishioka85}.
\Cref{app:relaxation-spectrum} derives why it holds.

The long-wavelength transport behavior is governed by the transition-rate matrix
eigenvalue $\lambda_1(\vb k)$.
Conservation of total probability guarantees that
$\mathbf A(\vb 0)$ has a zero eigenvalue.
Irreducibility of the transition network, a condition trivially satisfied by any
connected crystal lattice, guarantees this eigenvalue is simple (i.e.,
non-degenerate) by the Perron-Frobenius theorem for irreducible generator
matrices~\cite{HornJohnson2013} (\cref{app:relaxation-spectrum}).

The matrix $\overline{\mathbf A}(\vb k)$ is Hermitian for
every $\vb k$ (\cref{app:symmetrization}). Reversing $\vb k$ to $-\vb
k$ complex-conjugates its phase factors, and Hermiticity converts this
conjugation into a transpose, $\overline{\mathbf A}(-\vb k) = \overline{\mathbf A}(\vb
k)^{T}$.
Since transposition leaves eigenvalues unchanged, $\lambda_\sigma(-\vb
k)=\lambda_\sigma(\vb k)$ for every $\sigma$, so each eigenvalue is an even
function of $\vb k$.
Consequently \emph{all} odd-order terms in the Taylor expansion of $\lambda_1(\vb
k)$ about $\vb k=\vb 0$ vanish identically, including the linear term, and
the leading non-vanishing term is quadratic, with the next correction appearing
only at $O(k^4)$.\footnote{No inversion symmetry of the underlying crystal
lattice is required for this result; it follows purely from the Hermiticity of
$\overline{\mathbf A}(\vb k)$, itself a consequence of local detailed balance.
Physically, the vanishing linear term reflects the absence of a net particle
current in equilibrium.}

To show that the resulting quadratic coefficient $D_{ij}$ is indeed a
diffusion coefficient, the physically observable
quantity it governs should be identified first.
Fick's law refers to the total concentration
irrespective of which basis site a particle occupies. The
coarse-grained occupation $c(\vb l,t)\equiv\sum_\alpha P_\alpha(\vb l,t)$
therefore describes particle transport at large scale. Its Fourier component is
$c(\vb k,t) = \mathbf 1^T\tilde{\mathbf P}(\vb k,t)$, with
$\mathbf 1^T$ the left null eigenvector identified in
\cref{eq:constraint}. Expanding \cref{eq:general_solution} in the
eigenbasis of $\mathbf A(\vb k)$, with coefficients $a_\sigma(\vb k)$ fixed by
the initial condition, gives
\begin{equation}
c(\vb k,t) = \sum_{\sigma=1}^{N_s} a_\sigma(\vb k)\,
\big[\mathbf 1^T\vb p_\sigma(\vb k)\big]\, e^{-\lambda_\sigma(\vb k)t}.
\end{equation}
This shows that for $t \gg 1/\lambda_\sigma(\vb 0)$, $\sigma\ge2$, once the
fast local basis-site relaxations of \cref{app:relaxation-spectrum}
have decayed, every term but $\sigma=1$ is exponentially suppressed,
leaving $c(\vb k,t)\propto\exp(-\lambda_1(\vb k)t)$. This is the sense
in which $\lambda_1(\vb k)$ governs the macroscopically observable transport.

Comparing this asymptotic decay with the macroscopic diffusion equation
$\partial c/\partial t = D_{ij}\,\partial^2 c/(\partial x_i\partial x_j)$,
whose Fourier component obeys $c_{\vb k}(t)\propto\exp(-D_{ij}k_ik_j\,t)$,
and using the evenness of $\lambda_1(\vb k)$ established above, identifies
$\lambda_1(\vb k) = D_{ij}k_ik_j + O(k^4)$, i.e.\ \cref{eq:LambdaDij}. Thus
the quadratic coefficient $D_{ij}$ is the diffusion tensor.

The eigenvalues of the transition-rate matrix $\mathbf{A}$ are defined as solutions to the secular equation, \cref{eq:secular}. Therefore, the characteristic polynomial can be written using the root factorization formula
\begin{equation}
	f(\lambda,\vb{k}) = \prod_{\sigma=1}^{N_s} (\lambda - \lambda_{\sigma}(\vb{k}))\,.
	\label{eq:factor}
\end{equation}
Setting $\lambda = 0$ in \cref{eq:secular} and \cref{eq:factor} and equating them to each other, one obtains
\begin{equation}
	\prod_{\sigma=1}^{N_s}  \lambda_{\sigma}(\vb{k}) = (-1)^{N_s} \det[\matr{A}(\vb{k}) ]\,.
	\label{eq:prod}
\end{equation}
Koza~\cite{koza1999} used the characteristic polynomial and its derivatives at $\vb k=\vb 0$ to obtain the drift velocity and the diffusion tensor without calculating the stationary distribution.

Writing \cref{eq:prod} as $\lambda_1(\vb{k})\,g(\vb{k}) = (-1)^{N_s}\det\matr{A}(\vb{k})$
with $g(\vb{k})\equiv\prod_{\sigma=2}^{N_s} \lambda_\sigma(\vb{k})$ and
differentiating twice at $\vb{k}=\vb{0}$, the product rule leaves only one
nonzero term.
The other terms vanish because $\lambda_1(\vb 0)=0$ and because
\cref{eq:LambdaDij} contains no linear term, so that
$\partial_{k_i}\lambda_1|_{\vb 0}=0$.
What remains is
\begin{equation}
	(\partial_{k_i}\partial_{k_j}\lambda_1)|_{\vb{0}}\,g(\vb{0})
	= 2D_{ij}\prod_{\sigma=2}^{N_s}\lambda_\sigma(\vb{0}),
\end{equation}
where $D_{ij}=D_{ji}$ is used, since only the symmetric part of $D$ enters the
quadratic form.
Equating this to the same derivative of $(-1)^{N_s}\det\matr{A}(\vb{k})$ gives
\begin{equation}
	D_{ij} =  \frac{(-1)^{N_s}}{2} \left.
		\left. \left[ \frac{\partial^2 \det \matr{A}(\vb{k})}{\partial{k_i}\partial{k_j}} \right] \right|_{\vb{k} = 0}
	\middle/
		\prod_{\sigma=2}^{N_s}  \lambda_{\sigma}(\vb{0})\,.
	\right.
	\label{eq:_Dij}
\end{equation}

The denominator in \cref{eq:_Dij} can be expressed through a matrix $\matr{B}$,
constructed from $\matr{A}(\vb{k}=\vb{0})$ by replacing one row with ones, via
the identity $\prod_{\sigma=2}^{N_s}\lambda_\sigma(\vb{0}) = (-1)^{N_s-1}\det\matr{B}$,
proved in \cref{app:B-lemma} from the left and right null eigenvectors of
$\mathbf{A}(\vb{0})$ identified above.
The final expression for $D_{ij}$ is
\begin{equation}
	D_{ij} =  - \frac{1}{2} \left. 
		\left. \left[ \frac{\partial^2 \det \matr{A}(\vb{k})}{\partial{k_i}\partial{k_j}} \right] \right|_{\vb{k} = 0}
	\middle/
		\det \matr{B}\,.
	\right.
	\label{eq:Dij}
\end{equation}

This formula provides a closed-form expression that is suitable for the symbolic
derivation of diffusion tensor components directly from atomic-level data on
migration barriers and the vibrational properties of the crystal lattice.

Applying this equation to real-life examples remains difficult, so a reduction of
the matrix is desirable. Coarse-graining over crystal planes, proposed by Ishioka
and Koiwa, is one such reduction and is described in the next section.

\subsection{Coarse-graining of 3D diffusion problem onto an effective 1D network}
\label{subsec:coarse_graining}

Ishioka and Koiwa proposed reducing the diffusion process in a periodic
network from three to one dimension along a chosen transport direction.
The reduction yields the exact long-range diffusion coefficient.
It simplifies the symbolic derivation by reducing the size and complexity of
the transition-rate matrix.
In simple cases, this allows a manual analytical solution, as demonstrated in the original paper.
Their work leaves open how the projection modifies the transition-rate matrix and the underlying jump-network graph.
This section closes the gap by supplying the graph-theoretic interpretation of the procedure.

\subsubsection{Projection onto a chosen transport direction}

A reciprocal lattice vector $\vb{g} = \sum_i m_i\,\vb b_i$ with integer coefficients $m_i$ is, by definition, perpendicular
to the family of crystallographic planes $(hkl)$ it indexes.
Therefore, choosing the transport direction $\hat{\boldsymbol\xi} = \vb g / \lVert \vb g \rVert$ isolates
the relaxation of a small excitation added to one plane of that family (with the rest of the crystal at
equilibrium) as it diffusively spreads to the neighboring planes.

Substituting $\vb{k}=\kappa\hat{\boldsymbol\xi}$ into \cref{eq:LambdaDij} gives
$\lambda_1(\kappa\hat{\boldsymbol\xi}) \approx D_{ij}\hat{\xi}_i\hat{\xi}_j\,\kappa^2$,
a linear combination of the tensor components $D_{ij}$ along $\hat{\boldsymbol\xi}$.
Not every choice of $\hat{\boldsymbol\xi}$ reduces the transition-rate matrix equally well.
Directions of high symmetry maximize the number of basis sites that become equivalent under the projection
(\cref{subsubsec:reduction-equiv-sites}), and therefore minimize the size of the reduced matrix.
In the b.c.c. lattice, for instance, choosing $\hat{\boldsymbol\xi}
\parallel [111]$ places all octahedral sites on one plane and all
tetrahedral sites on another, collapsing the problem to a $2\times2$ matrix.
Diffusion in a cubic lattice is isotropic, so this single direction suffices to reconstruct the entire diffusion tensor.
This example of interstitial diffusion is discussed in detail in \cref{sec:code-validation}.
Lattices of lower symmetry require as many independent directions as the diffusion tensor has independent components.
In crystals of orthorhombic and higher symmetry the principal axes are fixed by the symmetry, and one coefficient per independent component suffices.
In monoclinic and triclinic crystals the principal axes are unknown in advance.
Up to six directions are then needed, and the tensor follows from a linear system for the six components, which is diagonalized afterwards (\cref{app:tensor-assembly}).

A primitive basis, denoted by the set of vectors $\{\vb{a}_1,\vb{a}_2,\vb{a}_3\}$, can be chosen such that
(i) the vector $\vb{a}_1$ has a non-zero component along the vector $\hat{\boldsymbol\xi}$, and
(ii) the vectors $\vb{a}_2,\vb{a}_3$ lie within crystallographic planes perpendicular to the vector $\hat{\boldsymbol\xi}$.
The first component of the cell index $l_1$ labels the planes perpendicular to $\hat{\boldsymbol\xi}$, while $(l_2,l_3)$ describe the in-plane position.
The position of a basis site $\alpha$ relative to these planes is its projection
\begin{equation}
	s_\alpha = \left( \vb{f}_\alpha \cdot \vb{g} \right) \bmod 1 \in [0,1) ,
	\label{eq:site-projection}
\end{equation}
where $\vb{f}_\alpha$ is the fractional coordinate of the site in the unit cell.
It is the coordinate of the plane through $\alpha$ in units of the interplanar
distance $d_{hkl}$.
Sites with equal $s_\alpha$ lie in the same plane perpendicular to
$\hat{\boldsymbol\xi}$, up to translations by $l_1$ unit cells along it.

Ishioka and Koiwa observed that the microscopic in-plane coordinates $(l_2,l_3)$ can be treated as internal degrees of freedom when only transport along $\hat{\boldsymbol\xi}$ matters.
These coordinates can then be summed over.
Concretely, the projected (plane-resolved) probability to find the diffuser at any basis site $\alpha$ lying within the plane $l_1$, regardless of its in-plane position, is
\begin{equation}
  P_\alpha(l_1,t)
  =
  \sum_{l_2,l_3}
  P_\alpha(l_1,l_2,l_3,t).
  \label{eq:planar-prob}
\end{equation}
This projection step converts the full three-dimensional diffusion problem into an effective one-dimensional diffusion between parallel planes (see \cref{app:projected_master} for details).
Note that the number of equations at this step is reduced to $N_1=n_1\times N_s$ due to summation over $l_2$ and $l_3$, where $n_1$ is the number of cells along the transport direction and $N_s$ is the number of basis sites in the unit cell.

The one-dimensional master equation is reached equivalently by restricting the three-dimensional transform
$\tilde P_{\alpha}(\vb k,t)$ of \cref{eq:Fourier} to wavevectors $\vb k=\kappa\hat{\boldsymbol\xi}$.
Since $\vb a_2,\vb a_3$ lie in the plane perpendicular to $\hat{\boldsymbol\xi}$ by construction, the phase
$\vb k\cdot\vb R_{\alpha}(\vb l)$ depends only on $l_1$, so the sum over $l_2,l_3$ in \cref{eq:Fourier} collapses
exactly onto $P_{\alpha}(l_1,t)$ of \cref{eq:planar-prob}:
\begin{equation}
  \tilde P_{\alpha}(\kappa\hat{\boldsymbol\xi},t)
  =
  e^{-i\kappa \hat{\boldsymbol\xi} \cdot \vb{r}_\alpha}
  \sum_{l_1} e^{-i\kappa  \hat{\boldsymbol\xi} \cdot \vb{a}_1 l_1}
  \sum_{l_2, l_3} P_\alpha(l_1, l_2, l_3, t).
  \label{eq:planar-Fourier}
\end{equation}
The symbol $\tilde P_{\alpha}(\kappa\hat{\boldsymbol\xi},t)$ therefore denotes the same quantity as before
and describes a plane wave propagating along $\hat{\boldsymbol\xi}$ with wavefronts perpendicular to it.
The result has the same form as \cref{eq:master_matrix2}, so the same approach for extracting the diffusion tensor
applies.
Later in this section, the dimensionless phase $\theta\equiv\kappa\,d_{hkl}$ is used in place of
$\kappa$, since it is built directly from the integer Miller indices $(hkl)$ without
requiring $d_{hkl}$ to be computed explicitly.
If a centering translation (for example to the cell center in the b.c.c. and
b.c.t. lattices), a screw axis or a glide plane shortens the period along
$\hat{\boldsymbol\xi}$ to $a_{1\xi}/n$ (see below), $d_{hkl}$ denotes the plane
spacing of the shortened lattice, which is $1/n$ of the spacing of the original
$(hkl)$ planes.
For the $6_3$ axis of the hcp lattice along $\langle0001\rangle$ these are the
$(0002)$ planes with $d=c/2$.
The same holds for the $(002)$ planes of a body-centered tetragonal lattice.

The projection onto planes leaves the number of equations after the Fourier transform equal to the number of basis sites $N_s$ in the unit cell.
Merging equivalent sites within each plane reduces this number, as described in the following section.

\subsubsection{Reducing the transition-rate matrix via equivalent sites}
\label{subsubsec:reduction-equiv-sites}

In complex non-Bravais lattices, some basis sites may be symmetry-equivalent.
In crystallography, the sites of a unit cell are partitioned into Wyckoff
positions.
Each position is a set of symmetry-equivalent sites with a common site point
group, the rotations and reflections that leave the site invariant.
Physically, a Wyckoff position is one type of local environment available to the
diffusing species (e.g., an octahedral or tetrahedral interstitial, or a
substitutional site for vacancy diffusion).
Its sites have the same solution energy and the same set of jump vectors.
The Wyckoff class of a basis site $\alpha$ is denoted as $t(\alpha)$.
Ishioka and Koiwa~\cite{ishioka85} call groups of equivalent sites
``sublattices.''
A sublattice must be closed under all lattice translations, which is not
necessarily the case for a set of sites of one Wyckoff class.
The terms Wyckoff class and equivalence class are used here instead.

\paragraph{Jump classification}
To construct a transition-rate matrix, a transition rate must be assigned to
each jump in a jump network.
A natural first attempt is to use the pair of Wyckoff classes, $t(\alpha)$ and
$t(\beta)$, since sites within one class share the same local environment and
solution energy.
However, this pair alone does not necessarily identify a unique jump type, as
multiple geometrically distinct jumps can connect a pair of Wyckoff classes
\footnote{A well-known example is vacancy diffusion in the hcp lattice, which contains
two sites per unit cell, both belonging to the same Wyckoff class. Despite
full site equivalence, there are two distinct jump types (within the
basal plane and between adjacent basal planes) that would be conflated by
Wyckoff-class labeling alone.}.
The rates must respect the crystal symmetry: jumps that a space-group operation
maps onto each other have equal rates.
Every operation of the full space group counts here.
The subgroup $G_\xi$ introduced below restricts only the merging of sites.
This is the only property of the rates used in the proof below.
\textit{SymDCT} therefore groups the directed jumps into orbits of the space
group.
An operation $\{\mathcal R|\vb t\}$ maps the jump $\alpha\to\beta$ with jump
vector $\vb h$ onto the jump $\alpha'\to\beta'$ with jump vector
$\mathcal R\vb h$, where $\alpha'$ and $\beta'$ are the sites that carry the
images of $\alpha$ and $\beta$.
Jumps of one orbit share one rate symbol.
A jump and its reverse fall into one orbit only if an operation interchanges
their end points, for example an inversion center midway between the two sites.
In a polar crystal the two directions can therefore have different rates.
The operations are taken from spglib, with the Wyckoff class of a site acting as
its atom type.

An earlier version of the code identified each jump type by the triplet
$(t(\alpha), t(\beta), \lVert \vb{h} \rVert)$.
This rule remains available as an option.
It cannot separate inequivalent jumps of equal length.
In a simple hexagonal lattice with one site per cell and $c=a$, the six in-plane
jumps and the two jumps along $c$ have the same triplet, but no operation
relates them.
The triplet imposes $W_a=W_c$, a relation that the symmetry does not require.
For all examples below both rules give the same classes.

\paragraph{Equivalence classes}
For a chosen transport direction $\hat{\boldsymbol\xi}$, sites may be merged only
by symmetry operations that keep this direction unchanged.
Let $G_\xi$ be the set of space-group operations whose rotation part
$\mathcal R$ satisfies
\begin{equation}
	\mathcal R\,\hat{\boldsymbol\xi}=\hat{\boldsymbol\xi} .
	\label{eq:xi-preserving}
\end{equation}
This holds for rotations about $\hat{\boldsymbol\xi}$, for mirror planes that
contain it, and for screw axes and glide planes parallel to it.
The set $G_\xi$ is closed under products and inverses, so it is a subgroup of
the space group.
Inversion centers and mirror planes perpendicular to
$\hat{\boldsymbol\xi}$ are excluded, since they reverse $\hat{\boldsymbol\xi}$ and turn the
phase of a jump into its complex conjugate.

Two basis sites belong to one \emph{equivalence class} if an operation of $G_\xi$
maps one onto the other, up to a lattice translation.
The classes, indexed by $c$, are thus the orbits of $G_\xi$ on the basis sites.
Every operation of $G_\xi$ maps each class onto itself.
This property is used in the proof of exactness below.
An equivalence class is a subset of a Wyckoff class and can be smaller.
Two sites of one Wyckoff class that are related \textit{only} by an inversion
center belong to different equivalence classes.

Most operations of $G_\xi$ map every plane perpendicular to
$\hat{\boldsymbol\xi}$ onto itself, so $\alpha$ goes to a site in the same plane.
A screw axis or a glide plane parallel to $\hat{\boldsymbol\xi}$ is an
exception: its translational part can shift $\alpha$ to another plane.
The class then contains sites from different planes.
Ishioka and Koiwa noted that a screw axis or a glide plane whose translation
along $\hat{\boldsymbol\xi}$ is $a_{1\xi}/n$ shortens the period of the
one-dimensional lattice from $a_{1\xi}$ to $a_{1\xi}/n$ and reduces the number
of sublattices by the factor $n$~\cite{ishioka85}.
Such an operation maps a plane perpendicular to $\hat{\boldsymbol\xi}$, together
with its sites, onto another plane of the same family, shifted along
$\hat{\boldsymbol\xi}$ by $a_{1\xi}/n$.
The probabilities are summed over each plane, so only the coordinate along
$\hat{\boldsymbol\xi}$ remains.
The arrangement of the sites inside the plane therefore has no effect on the
reduced problem.
The two planes are equivalent in the one-dimensional description.
In the present formulation this appears as the merging of sites from different
planes into one class.
In the reduced matrix, a class is labelled by the label of its sites followed by
a number, for example O0, O1, etc.
The number counts the classes with the same label in order of increasing plane
coordinate $s_\alpha$ (\cref{eq:site-projection}), taking the smallest $s_\alpha$
of a class that spans several planes.

\paragraph{Reduction formula}
Merging the sites of each equivalence class reduces the size of the
transition-rate matrix entering the master equation.
Consider an $N_c\times N_s$ indicator matrix $\matr{R}$ mapping each site
to its equivalence class.
For every basis site $i$ it has a single nonzero entry
in the row corresponding to the class $C_a$ of that site, and zeros elsewhere, so that
\begin{equation}
    R_{ai} =
\begin{cases}
1, & i \in C_a,\\
0, & i \notin C_a.
\end{cases} \qquad a = 1,\dots,N_c,\quad
    i = 1,\dots,N_s\,.
\end{equation}
With its help, the aggregation of basis-site probabilities (as well as their
Fourier transforms) across the equivalence classes is the multiplication
\begin{equation}
	\vb{P}' = \matr{R}\,\vb{P}.
\end{equation}
The right-hand side of $\dot{\vb{P}}' = \matr{R}\,\matr{A}\,\vb{P}$ depends on the
full vector $\vb{P}$ in general.
The dynamics of $\vb{P}'$ close on the reduced space only if there is a matrix
$\matr{A}'$ with
\begin{equation}
    \matr{R}\,\matr{A} = \matr{A}'\,\matr{R}\,.
    \label{eq:closure-condition}
\end{equation}
For non-overlapping classes $\matr{R}\matr{R}^{+}=\matr{I}$, where
$\matr{R}^{+}$ is the Moore--Penrose pseudoinverse of $\matr{R}$.
Multiplying \cref{eq:closure-condition} by $\matr{R}^{+}$ from the right gives
\begin{equation}
    \matr{A}' = \matr{R}\,\matr{A}\,\matr{R}^{+}.
    \label{eq:reduction-general}
\end{equation}
The closure condition \cref{eq:closure-condition} implies
\cref{eq:reduction-general}.
Satisfying \cref{eq:reduction-general} does not ensure closure.
The right-hand side of \cref{eq:reduction-general} yields a matrix $\matr{A}'$
for any $\matr{R}$ and $\matr{A}$, including those that violate
\cref{eq:closure-condition}.
Such a matrix describes the exact reduced dynamics,
$\dot{\vb{P}}'=\matr{A}'\vb{P}'$, only if \cref{eq:closure-condition} holds.

The Fourier transform acts on the cell index and $\matr{R}$ acts on the basis
index.
The same relations therefore hold for the Fourier-transformed quantities at any
fixed $\vb k$, and \cref{eq:reduction-general} takes the form
\begin{equation}
  \matr{A}'(\vb{k}) = \matr{R}\,\matr{A}(\vb{k})\,\matr{R}^{+} .
  \label{eq:reduced-A-of-k}
\end{equation}

\paragraph{Condition for an exact reduction}
Substituting \cref{eq:reduction-general} into \cref{eq:closure-condition} and
moving all terms to one side gives
\begin{equation}
    \matr{R}\,\matr{A}\,(\matr{I}-\matr{\Pi}) = 0,
    \qquad \matr{\Pi}\equiv\matr{R}^{+}\matr{R}.
\end{equation}
The product $\matr{R}\matr{R}^{+}$ is the identity matrix of the class space.
The product $\matr{\Pi}$ is an averaging (projection) operator that replaces
each site probability by the mean over its class.
It differs from the identity matrix, so the condition restricts the matrix
$\matr{A}$.
The matrix \cref{eq:reduction-general} exists for any $\matr{A}$, and the
condition selects those $\matr{A}$ for which it gives an exact reduction.
For the elements, $(\matr{R}\matr{A})_{cj}=\sum_{i\in c}A_{ij}$ and
$(\matr{A}'\matr{R})_{cj}=A'_{cd}$ for $j\in d$, so the condition reads
\begin{equation}
    \sum_{i\in c} A_{ij}(\vb k) = A'_{cd}(\vb k)
    \qquad \text{for every } j\in d .
    \label{eq:lumpability}
\end{equation}
The left side is the total rate from site $j$ into the class $c$, with the
phases of the jumps.
The right side depends only on the class $d$ of $j$, so this total rate must be
the same for all sites of the class $d$.

Ishioka and Koiwa define the class probability as the sum of the probabilities
of equivalent sublattices, which is $\vb{P}'=\matr{R}\vb{P}$ here.
They state without proof that its time derivative can be written in terms of the
class probabilities only~\cite{ishioka85}.
With \cref{eq:ft_W_ba_specific} and \cref{eq:Matrix_A_elements_specific}, their
rule for summing the jump rates becomes an explicit expression for the reduced
matrix,
\begin{equation}
    A'_{cd}(\vb k) =
    \sum_{\alpha\in c}\ \sum_{\vb h_{\beta\alpha}}
    W_{\beta\alpha}(\vb h_{\beta\alpha})\,e^{-i\vb k\cdot\vb h_{\beta\alpha}}
    - \delta_{cd}\,w_{\beta},
    \qquad \forall\,\beta\in d,
    \label{eq:A-reduced-explicit}
\end{equation}
where $\vb h_{\beta\alpha}$ runs over the jump vectors from $\beta$ to $\alpha$.
A partition of the sites into equivalence classes with this property is called
\textit{lumpable} in the theory of Markov chains~\cite{kemeny76,buchholz94} and
\textit{equitable} in graph theory~\cite{godsil01}.

The following shows that the classes defined above satisfy
\cref{eq:lumpability} by construction.
\begin{lemma}
Let the classes be the orbits of $G_\xi$ and let
symmetry-equivalent jumps have equal rates.
Then \cref{eq:lumpability} holds for every wave vector
$\vb k=\kappa\hat{\boldsymbol\xi}$ along the transport direction.
\end{lemma}
\begin{proof}
For a given source site $\beta$, a jump contributes to
\cref{eq:A-reduced-explicit} through three quantities: its rate $W$, the class
of its target site and its displacement $\hat{\boldsymbol\xi}\cdot\vb h$ along
the transport direction, which sets the phase
$e^{-i\kappa\hat{\boldsymbol\xi}\cdot\vb h}$.
It remains to show that the sets of these quantities for $\beta$ and for another
site $\beta'=S\beta$ of the class $d$, with $S\in G_\xi$, coincide.
The operation $S$ carries the surroundings of $\beta$ onto those of $\beta'$.
The jump from $\beta$ to $\alpha$ with vector $\vb h$ becomes the jump from
$\beta'$ to $\alpha'=S\alpha$ with vector $\mathcal R\vb h$.
The translational part of $S$ does not enter, because $\vb h$ is the difference
of two positions.
By symmetry, the two jumps have the same rate,
$W_{\beta\alpha}(\vb h)=W_{\beta'\alpha'}(\mathcal R\vb h)$, and the sites
$\alpha$ and $\alpha'$ belong to the same class, because $S$ maps each class
onto itself.
Their displacements along $\hat{\boldsymbol\xi}$ are also equal.
Since $\mathcal R$ is orthogonal and
$\mathcal R\hat{\boldsymbol\xi}=\hat{\boldsymbol\xi}$,
$\hat{\boldsymbol\xi}\cdot\mathcal R\vb h
=\mathcal R\hat{\boldsymbol\xi}\cdot\mathcal R\vb h
=\hat{\boldsymbol\xi}\cdot\vb h$.
Every term of \cref{eq:A-reduced-explicit} and the escape rate $w_\beta$ are
therefore the same for $\beta$ and $\beta'$, for every $\kappa$.
\end{proof}

If \cref{eq:lumpability} holds and $\matr{A}\vb v=\lambda\vb v$, then
$\matr{A}'(\matr{R}\vb v)=\matr{R}\matr{A}\vb v=\lambda\,\matr{R}\vb v$.
The eigenvalues of $\matr{A}$ that belong to eigenvectors with
$\matr{R}\vb v\neq0$ are therefore eigenvalues of $\matr{A}'$.
The eigenvector of the diffusion branch tends to the positive stationary
distribution at $\vb k\to\vb 0$, so $\matr{R}\vb v\neq0$.
This explains why the reduced matrix still includes the diffusion branch,
$\lambda_1(\theta)$, thus providing the correct diffusion coefficient
$D_{\xi\xi}$.
The remaining eigenvalues of $\matr{A}$, with $\matr{R}\vb v=0$, describe the
relaxation inside the classes and are not part of the reduced description.

The lemma gives a sufficient condition.
Equation \cref{eq:lumpability} can also hold for other choices of the classes.
\textit{SymDCT} therefore tests \cref{eq:lumpability} symbolically for each
requested direction.
The test is needed when classes are built by other rules (for example from
Wyckoff positions alone), when merges are forced, or when the rates are changed
so that symmetry-equivalent jumps no longer have equal rates.
By default, if a merge is not lumpable, \textit{SymDCT} splits the classes into
the coarsest lumpable partition.

The merging of two equivalent sites is illustrated for the hcp vacancy in
\cref{sec:example-hcp-vacancy}.

\subsubsection{Graph description of lattice diffusion: real space and Fourier space}

The diffusion of a species across the available sites of a 3D crystal lattice can be described as a random walk on a directed graph.
Each node represents a stable position of the diffusing species in the lattice, or more generally a metastable state of the system characterized by its energy.
Directed edges connect pairs of nodes and represent elementary jumps between sites.
Each edge carries a weight equal to the transition rate, the probability of the jump occurring per unit time.
Incoming and outgoing transition rates between a pair of sites are generally unequal.
Each connected pair of nodes therefore requires two oppositely directed edges.

\paragraph{The Fourier-space graph}
Just as the real-space transition-rate matrix $\matr{A}$ defines a graph
whose nodes are individual sites and whose edges carry the jump rates
$W$, its Fourier-transformed counterpart $\matr{A}(\vb{k})$ defines an
analogous graph in Fourier space, for each fixed $\vb{k}$. Its nodes are
the Fourier-amplitude probabilities $\tilde{P}_{\alpha}(\vb{k},t)$, one
per basis site $\alpha$.
The real-space graph has one node per lattice site $(\alpha,\vb l)$.
Physically, $\tilde{P}_{\alpha}(\vb{k},t)$ is the amplitude of a
sinusoidal perturbation of the equilibrium occupation of basis site
$\alpha$, modulated with wavevector $\vb{k}$ across the crystal, the
same plane-wave picture introduced at the start of this section.
Formally, $\matr{A}(\vb{k})$ is a weighted graph Laplacian with
phase-twisted edges for every $\vb{k}$.
Its off-diagonal entries are the directed edge weights and its diagonal entries
are minus the total outgoing weight of each node.
The correspondence goes both ways, so the Fourier-space graph can be
reconstructed directly from $\matr{A}(\vb{k})$ with no information lost.
After the Fourier transform, the cell index $\vb l$ no
longer appears anywhere.
The sum over unit cells in the real-space graph is replaced by a sum over jump
vectors.
Incoming and outgoing edge weights behave differently under this replacement.
The incoming weight of the edge from $\beta$ into $\alpha$ is
$w_{\beta\alpha}(\vb{k})$ of \cref{eq:ft_W_ba_specific}.
Each real jump vector $\vb h$ connecting a $\beta$-site to an $\alpha$-site
keeps its own phase $e^{-i\vb{k}\cdot\vb h}$.
This phase depends only on the displacement of the jump perpendicular to the
planes of constant phase, which are normal to $\vb k$.
The weight $w_{\beta\alpha}(\vb{k})$ is therefore a phase-weighted sum over
jump vectors.
It has the form of the structure factor in X-ray diffraction, a sum over atomic
positions with phases set by the planes perpendicular to the scattering vector.
Physically, $w_{\beta\alpha}(\vb{k})$ couples the amplitudes of a plane wave of
occupation modulation, with wavevector $\vb k$, on the basis sites $\beta$ and
$\alpha$.
The total escape rate of $\alpha$, summed over every outgoing edge, is
$w_{\alpha}=\sum_{\beta} w_{\alpha\beta}(\vb 0)$
(\cref{eq:total_outgoing_rate_w_alpha}).
This total does not depend on which unit cell $\alpha$ occupies
(\cref{app:fourier_transform}).
It factors out of the Fourier sum unchanged and acquires no phase.
This is the finite, $N_s$-node graph
that the equivalence-class reduction of
\cref{subsubsec:reduction-equiv-sites} acts on, for any fixed $\vb{k}$.

\paragraph{The Fourier-space quotient graph}
The equivalence-class reduction acts on the Fourier-space graph exactly as
it does in real space.
By \cref{eq:lumpability}, all nodes of a class have the same total edge weight into any other class, so the quotient is well defined.
Merging classes replaces the $N_s$ nodes of the graph by an
$N_c$-node quotient graph, one node per equivalence class $c$, with
transition weights $\matr{A}'(\vb{k})=\matr{R}\,\matr{A}(\vb{k})\,
\matr{R}^{+}$ (\cref{eq:reduced-A-of-k}). Off-diagonal ($c\neq d$)
entries aggregate every edge between the two classes.
Diagonal ($c=d$) entries contain the escape rate and the jumps between sites of
the same class, which keep their phases when these sites lie in different
planes.
At $\vb k=\vb 0$ the diagonal entry reduces to minus the net rate to other
classes.

\subsubsection{Diffusion coefficient from the determinant formula}

Restricting $\vb{k} = \theta\vb{g}$ in \cref{eq:reduced-A-of-k}, with the
reciprocal lattice vector $\vb{g}$ and the dimensionless phase
$\theta=\kappa\,d_{hkl}$ introduced above, gives the reduced transition-rate matrix along the chosen transport direction.
Below, $\matr{A}'(\theta)$ denotes this restriction, $\matr{A}'(\theta\vb{g})$,
matching the notation $A(\theta)$ used by Ishioka and Koiwa for the same
one-dimensional reduction.
The reduction and the restriction of the wavevector $\vb{k}$ to the transport
direction preserve the left and right null eigenvectors of the transition-rate
matrix and its structure as a weighted graph Laplacian.
The diffusion coefficient along $\hat{\boldsymbol\xi}$ can therefore be found
using \cref{eq:Dij}, where $\matr{A}(\vb{k})$ is replaced by
$\matr{A}'(\theta)$.
Since $\lVert\vb{g}\rVert = 1/d_{hkl}$, converting the derivative from the
Miller-index-built $\vb{g}$ to the physically normalized direction
$\hat{\boldsymbol\xi}$ introduces a factor $d_{hkl}^2$ (\cref{app:gradient}),
which gives
\begin{equation}
  D_{\xi\xi}
  = -\frac{1}{2}\, d_{hkl}^2
  \frac{\partial_\theta^2 \det \matr{A}'(\theta)\big\rvert_{\theta=0}}{\det \matr{B}'},
    \label{eq:D-xi-xi}
\end{equation}
where $\matr{B}'$ is constructed from $\matr{A}'(\vb{0})$ by replacing one row
with ones, exactly as $\matr{B}$ is constructed from $\matr{A}(\vb{0})$ in
\cref{eq:Dij}.
The row-independence proof of \cref{app:B-lemma} carries over unchanged, since
it relies only on the existence of left and right null eigenvectors of the
transition-rate matrix, whatever its dimension.

\paragraph{Graph-theoretic interpretation of the diffusion-coefficient formula}

The diffusion coefficient in \cref{eq:Dij} is obtained from the second
derivative of $\det\matr A(\theta\vb g)$ at $\theta=0$.
The determinant formula has a graph-theoretic reading that gives it a physical
meaning.

Consider a particular jump in the periodic jump network, with jump
vector $\vb h$. As can be seen from \cref{eq:ft_W_ba_specific}, its contribution
to the corresponding off-diagonal element of the Fourier-space transition-rate
matrix contains the phase factor $\exp\left(-i\theta\hat{\boldsymbol\xi}\cdot\vb h\right)$.

By the Leibniz formula, the determinant is a sum over permutations $\varphi$ of
products of matrix elements,
\begin{equation}
\det\matr A=\sum_{\varphi\in S_{N_c}}\operatorname{sgn}(\varphi)
\prod_{\alpha=1}^{N_c}A_{\alpha,\varphi(\alpha)} .
\label{eq:leibniz-determinant}
\end{equation}
where $S_{N_c}$ is the set of all permutations of the $N_c$ site classes.
Thus, each term in the determinant selects exactly one matrix element from
each row and exactly one from each column.

Every permutation decomposes uniquely into disjoint cycles, and every site class
belongs to exactly one cycle.
In the jump-network representation, each cycle corresponds to a closed chain
of transitions (directed jumps) between classes, starting and ending at the
same class.
A diagonal element contains the escape rate from the class, which carries no
transport phase and does not depend on $\theta$, and the jumps between sites of
the same class, which keep their phases.
Formally, a diagonal element is treated as a transition from a class to itself,
that is, as a one-element cycle.

Consider one such cycle, with $\alpha_{q+1}=\varphi(\alpha_q)$,
\begin{equation}
\alpha_1\rightarrow\alpha_2\rightarrow\cdots
\rightarrow\alpha_m\rightarrow\alpha_1,
\end{equation}
corresponding to the product of the matrix elements
$A_{\alpha_1\alpha_2},A_{\alpha_2\alpha_3},\ldots,A_{\alpha_m\alpha_1}$.
Each such matrix element is generally a sum over all distinct jumps
connecting the same two classes.
Expanding these sums amounts to selecting, for this particular cycle
contribution, one jump for each occurrence.

For a particular choice of one jump vector $\vb h_q$ for each step of the
cycle, the product of the corresponding phase factors can be combined into
a single exponential,
\begin{align}
\prod_{q=1}^{m}
\exp\left(-i\theta\hat{\boldsymbol\xi}\cdot\vb h_q\right)
&=
\exp\left(
-i\theta
\sum_{q=1}^{m}
\hat{\boldsymbol\xi}\cdot\vb h_q
\right) \nonumber\\
&=
\exp\left(-i\theta\Delta_\xi\right),
\label{eq:cycle-phase}
\end{align}
where
\begin{equation}
\Delta_\xi =
\hat{\boldsymbol\xi} \cdot \sum_{q=1}^{m}\vb h_q
\label{eq:cycle-displacement}
\end{equation}
is the total displacement of the cycle projected onto the transport
direction. The second derivative can therefore be taken directly on this
single exponential, without separately considering derivatives of the
individual factors.
A term of the determinant is a product of disjoint cycles, and the phase
factors of all its cycles multiply.
The total phase of the term is $\exp\bigl(-i\theta\sum_c\Delta_{\xi,c}\bigr)$,
where the sum runs over the cycles $c$ of the term.

This quantity has a simple geometrical meaning. A cycle returns to the same
site class. For a class that contains one site per unit cell, the total
displacement of the cycle is a lattice translation (including zero translation
for local cycles),
\begin{equation}
\sum_{q=1}^{m}\vb h_q=\vb T,
\qquad
\vb T\ \text{a lattice translation}.
\label{eq:cycle-lattice-translation}
\end{equation}
Consequently, $\Delta_\xi$ is the component of this lattice translation
along the transport direction. For transport normal to the $(hkl)$ planes,
it can be written as
\begin{equation}
\Delta_\xi=N d_{hkl},
\qquad N\in\mathbb Z,
\label{eq:cycle-displacement-planes}
\end{equation}
where $N$ is the net lattice translation of the cycle measured in units of
the interplanar spacing. A cycle with $N=0$ is a local cycle. It has zero net
displacement along the transport direction and gives no contribution to global
mass transport.
On the other hand, a cycle with $N\neq0$ connects the
reference unit cell to its periodic image displaced along that direction, thus
contributing to the global mass transport with $\vb T$.

A class that spans several planes arises from a centering translation, a screw axis or a glide plane
along $\hat{\boldsymbol\xi}$ (\cref{subsubsec:reduction-equiv-sites}).
A cycle can then end at another site of the same class.
Its net displacement along the transport direction is an integer multiple of
$d_{hkl}/n$, where $d_{hkl}/n$ is the translation of the symmetry operation along $\hat{\boldsymbol\xi}$.
In this case, $N$ in \cref{eq:cycle-displacement-planes} is an integer multiple
of $1/n$.

The second derivative of the cycle contribution is now immediate:
\begin{equation}
    \left.
    \frac{\partial^2}{\partial\theta^2}
    \exp\left(-i\theta\Delta_\xi\right)
    \right|_{\theta=0} =-\Delta_\xi^2.
    \label{eq:cycle-second-derivative}
\end{equation}
Thus the second derivative assigns to a single cycle a factor equal to the
square of its net displacement along the transport direction. In terms of
the lattice translation,
\begin{equation}
\Delta_\xi^2=N^2d_{hkl}^2.
\label{eq:cycle-second-derivative-lattice}
\end{equation}
For a term with several cycles, the factor is the square of the total net
displacement of its cycles, $\bigl(\sum_c\Delta_{\xi,c}\bigr)^2$.
Cycles with opposite net displacements within one term reduce this factor.

This gives the direct interpretation of the second derivative of the
determinant. The determinant combines individual jumps into closed cycles,
and the phase factors of the jumps in each cycle combine into a single phase
determined by the total displacement of that cycle. The second derivative
then extracts the square of the total displacement of the cycles in each term.
Cycles with zero net
displacement do not contribute to the second derivative, although they can
contribute to $\det\matr B$.

The same argument applies after symmetry reduction of equivalent site
classes.
A symmetry operation may provide a smaller translational period for the reduced
description.
The physical wave vector $\vb k$ and the physical displacement of a cycle remain
unchanged.
The reduced representation therefore changes only the parametrization of the
periodic problem, and the diffusion coefficient stays the same.

The positions of individual sites inside the unit cell do not enter the
geometrical factor $d_{hkl}^2$.
They are contained in the jump vectors $\vb h_q$, and only the sum of these
vectors over a closed cycle enters the phase.
This sum is fixed by the periodicity of the crystal.
The relevant length is therefore the interplanar distance $d_{hkl}$, or its
fraction $d_{hkl}/n$ for classes related by a centering translation, a screw axis or a glide plane.

The overall procedure has three steps.
\begin{enumerate}
  \item Start from the full master equation on the crystal graph and its Fourier
  transform $\matr{A}(\vb{k})$ (\cref{app:fourier_transform}).
  \item Use crystal symmetries to group equivalent sites into equivalence
  classes (\cref{eq:xi-preserving}) and construct the reduced matrix
  $\matr{A}'(\vb{k}) = \matr{R}\,\matr{A}(\vb{k})\,\matr{R}^{+}$.
  \item Restrict to $\vb{k} = \theta\vb{g}$ and compute $D_{\xi\xi}$ from $d_{hkl}^2$
  times the second derivative of $\det\matr{A}'(\theta)$ at $\theta=0$, divided by $\det\matr{B}'$ (\cref{eq:D-xi-xi}).
\end{enumerate}

This symmetry-based reduction lowers the size of the matrix entering
\cref{eq:Dij} from $N_s\times N_s$ to $N_c\times N_c$, simplifying the
symbolic evaluation of the diffusion tensor along any chosen transport direction.

\section{Software architecture and workflow}
\label{sec:Implementation}

\textit{SymDCT} is implemented in Python and relies on SymPy for all
symbolic manipulation, namely constructing the transition-rate matrix $\matr{A}(\vb{k})$, forming the determinant and its derivatives, and building the normalization matrix $\matr{B}$ of \cref{eq:Dij}.
It uses \texttt{pymatgen} and \texttt{spglib} for crystallographic symmetry
analysis, and \texttt{NetworkX} for the jump-network graph representation.
The package translates the theory of \cref{sec:Background} into four pipeline
stages.
Each stage is implemented as a small, independent subpackage under \texttt{src/}.
It can be imported as a module and also run as a standalone command-line tool
(\texttt{python -m src.\textless stage\textgreater}).
Three further modules are shared across stages.
The modules \texttt{symmetry\_context} and \texttt{jump\_network} provide
symmetry and graph-assembly infrastructure, and \texttt{common\_utils} collects
I/O and bookkeeping helpers.

\begin{figure}[ht]
	\centering
	\includegraphics[width=\linewidth]{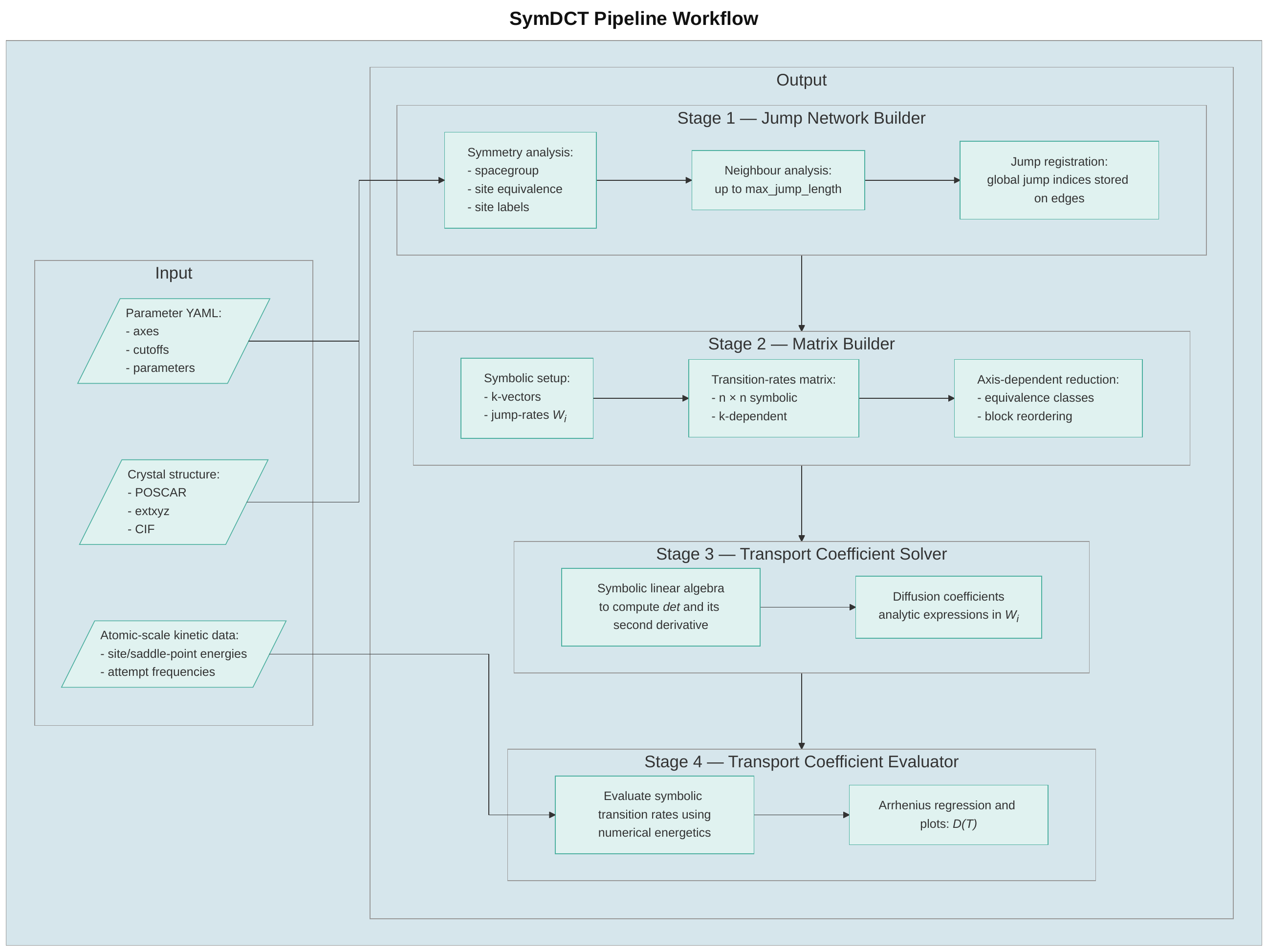}

	\caption{The four stages of the \textit{SymDCT} work and data flow, from
	input crystal structure and kinetic data to the Arrhenius-evaluated
	diffusion coefficients.}
	\label{fig:workflow}
\end{figure}

A reference orchestration script (\texttt{main.py}) chains all four stages
in a single process from one YAML parameter file, e.g.
\begin{quote}
	\texttt{python main.py examples/hcp\_vac/input/hcp\_vac.yaml}
\end{quote}
avoiding redundant re-computation of the symmetry analysis between stages.
Each stage can equally be run independently through its own file-based
CLI, using the jump-network graph, refined structure, and energetics
files written by the previous stage as input; the repository
documentation gives the full command-line reference for each stage.

\subsection{Stage 1: jump-network construction and refinement}
The geometry stage (\texttt{jump\_network\_builder}) reads a crystal structure,
including the jump-network sites, in \texttt{POSCAR} format (\texttt{extxyz} and
\texttt{CIF} are also accepted) and a set of pairwise distance cutoffs.
It performs symmetry analysis to obtain a refined, symmetrized structure,
enumerates neighboring jumps up to a maximum length, groups the directed jumps
into classes that space-group operations relate (\cref{subsec:coarse_graining}),
and assembles the directed multigraph of \cref{eq:master} together with a
template for the user-supplied site and saddle-point energies.
The input key \texttt{jump\_classification} with the value \texttt{triplet}
selects the older rule by start site, end site, and jump length instead of the
orbits.

Constructing a jump network
requires not only the positions of the sites but also which pairs of sites are
linked by a diffusion jump, i.e., connectivity that is typically unknown before
DFT or static MD calculations of diffusion paths and saddle-point energies have
been performed.
To bootstrap this connectivity, \textit{SymDCT} can build a neighbor
list from a single cutoff distance common to all sites; for finer control,
pairwise cutoffs can instead be given in \texttt{cutoffs.yaml} for each pair of
site types, identified by the species symbols of the input structure. Such cutoffs may still
connect some pairs of sites that are not, in fact, joined by a real jump; these
can be removed by setting their rate to zero through the
\texttt{tweak\_transition\_rates} parameter. The same mechanism allows
transition rates to be adjusted more generally, for example by merging rates
expected to be nearly equal into a single symbol to simplify the resulting
expression, or by temporarily zeroing a rate to isolate its contribution to
the resulting DC.

\subsection{Stage 2: matrix construction and reduction}
The matrix stage (\texttt{matrix\_builder}) builds the full symbolic
transition-rate matrix $\matr{A}(\vb{k})$ from the jump-network graph produced
by the previous stage.
A calculation
can start directly from this second stage if a jump-network graph in the format
accepted by \texttt{matrix\_builder} is supplied instead of a crystal structure,
decoupling DC evaluation from any specific structure source and allowing it
to proceed from an arbitrary graph. The full matrix $\matr{A}(\vb{k})$ is
assembled first and then reduced separately for each requested transport
direction, following the coarse-graining approach of
\cref{subsec:coarse_graining}. Both the full and reduced matrices are exported
in several formats, including ones readable by computer-algebra systems such as
Wolfram Mathematica, for manual inspection if needed.
Sites are merged if they are related by a space-group operation that
satisfies \cref{eq:xi-preserving} (\cref{subsubsec:reduction-equiv-sites}).
For every direction along which sites are merged, \textit{SymDCT} tests the
lumpability condition \cref{eq:lumpability} symbolically on the full matrix and
reports the result.
Two optional input keys control the merge.
The key \texttt{site\_equivalence} selects the equivalence relation.
The default \texttt{axis\_orbit} uses the operations of
\cref{eq:xi-preserving}.
The value \texttt{plane\_orbit} admits only operations that keep every site in
its plane and gives larger matrices with the same $D$.
The value \texttt{orbit} selects the classical space-group orbit, and
\texttt{wyckoff} the Wyckoff letter.
The key \texttt{merge\_classes} selects the action for a merge that is not
lumpable.
With \texttt{check} (default), the classes are split to the coarsest lumpable
partition, and the rate relations that would make the merge exact are printed.
With \texttt{force}, the merge is performed anyway, and the printed relations
have to be imposed on the result.

\subsection{Stage 3: symbolic solving and computational cost}
The solver stage (\texttt{transport\_coefficient\_solver}) evaluates the
determinant formula \cref{eq:Dij} (or its coarse-grained
specialization) symbolically on the reduced matrix.
It returns a closed-form expression for $D_{ij}$ in terms of the jump-rate
symbols $W_i$.
Symbolic determinant expansion scales combinatorially with the matrix size and
with the number of distinct jump rates, so this is the most computationally
intensive step of the pipeline.
The simple examples discussed in \cref{sec:code-validation} can be solved quickly
on a standard desktop or laptop computer.
Cases with many distinct jump rates, such as interstitial hydrogen in
Be$_{12}$Ti (\cref{sec:be12ti-h}), may require porting the code to high-performance computing
infrastructure or further optimization of the symbolic engine.
The reduced matrix can also be exported and solved in Wolfram Mathematica with the supplied script \texttt{solve\_dc.wls}.
The computational limit therefore originates in the SymPy symbolic engine that
the package currently uses, and the method itself has no such limit.

\subsection{Stage 4: numeric evaluation}
The evaluation stage (\texttt{transport\_coefficient\_evaluator}) substitutes
Arrhenius-law jump rates, computed from user-supplied migration energies and
attempt frequencies, into the symbolic $D_{ij}(W_i)$ expression and produces
Arrhenius plots of $D$ versus temperature.
It is the only step that requires knowledge of energies and vibrational
frequencies.
Although vibrational
properties can be routinely calculated using DFT or static MD approaches, DCs
depend more strongly on the saddle-point energies, which enter the exponent of
the Arrhenius law, than on the prefactors, which depend on vibrational
frequencies. The evaluation is therefore often simplified by using a single
characteristic vibrational frequency (e.g.\ the Debye frequency) for all
jumps; this is the default option in \texttt{energetics.yaml}. However, a full
vibrational analysis can also be performed and incorporated following harmonic
transition state theory~\cite{VINEYARD1957121}, in which case individual
attempt frequencies can be supplied per jump in the same file.
Despite their algebraic complexity, the resulting DC expressions can be
evaluated very efficiently once obtained.
This is an advantage over methods that require a new simulation for each
set of conditions.

\subsection{Usability} Installing \textit{SymDCT} requires Python~3.12 or
later, with dependencies (SymPy, \texttt{pymatgen}, \texttt{spglib},
\texttt{NetworkX}, and \texttt{pytest} for the test suite) pinned in
\texttt{pyproject.toml} and installable via a standard Python package manager
(\texttt{pip} or \texttt{uv}) after cloning the repository. A calculation is
then driven end to end by a single YAML parameter file together with the
structure file itself.
Running the geometry stage produces a template energetics file, which the user
completes with site energies and, per jump, saddle-point energies and attempt
frequencies. The remaining stages then require no further manual input.
The source code is available at \url{https://github.com/vladimirovpv/SymDCT} under the MIT licence.
The version described here (0.1.2) is archived at Zenodo, \url{https://doi.org/10.5281/zenodo.24561389}.

\subsection{Verification and Examples} Two complementary layers of verification are used. Technical correctness (ensuring that each stage produces internally consistent, regression-stable output) is verified using a \texttt{pytest} test suite that exercises each stage individually and the full pipeline end-to-end. Scientific verification (ensuring that the resulting diffusion coefficients reproduce known analytical results) uses the same input files for each stage, covering the crystal systems discussed in \cref{sec:code-validation}, namely hexagonal close-packed vacancy diffusion, a body-centered cubic interstitial network, and interstitial diffusion over octahedral and tetrahedral positions in an HCP crystal. The latter two cases are taken from the original work of Ishioka and Koiwa~\cite{ishioka85}; the vacancy case is derived independently.
For the directions used in the examples, the lumpability test reports that the
reduction is exact.
The hcp interstitial case reproduces the closed-form results of Ishioka and
Koiwa, including the three-sublattice reduction along $c$.
The test suite also contains a counterexample.
A pair of sites that are related only by an inversion center in their plane
falls into two classes under \cref{eq:xi-preserving}.

\section{Examples used for code validation}
\label{sec:code-validation}

Equivalent sites are merged only if the lumpability condition
\cref{eq:lumpability} holds, and \textit{SymDCT} reports the result of this
test for each direction.
In the examples below the test is passed for all directions that are used.

\subsection{Vacancy diffusion on the hcp lattice}
\label{sec:example-hcp-vacancy}

As a first, simple validation case, consider vacancy diffusion on a
hexagonal close-packed (hcp) lattice, which allows for two distinct jump classes,
namely within the basal plane, with a rate of $W_b$, and between adjacent basal planes,
with a rate of $W_a$.
The hcp unit cell contains two symmetry-equivalent atoms.
However, to illustrate the coarse-graining approach, these sites will be
treated as distinct at the beginning of this section.
The further reduction by merging the two sites is shown at the end of this
section.
Due to the hexagonal lattice symmetry, the diffusion tensor is diagonal with
two independent components, one within the basal plane and one along the
crystallographic $c$-axis.
The in-plane component is the same for every direction in the basal plane.
This holds for the tensor of rank two in the limit of small $k$ (see the end
of this section).

\begin{figure}[ht]
	\centering
	\includegraphics[width=0.6\linewidth]{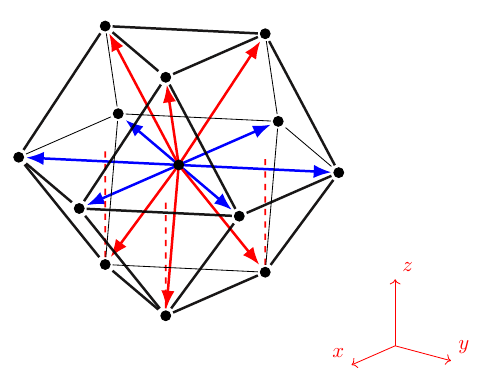}
	\caption{Vacancy jump network connecting nearest-neighbor sites of the hcp
	lattice. Blue arrows indicate jumps within the basal plane ($W_b$); red
	arrows show interplanar jumps ($W_a$).}
	\label{fig:hcp_vacancy}
\end{figure}

Each lattice site has 6 nearest neighbors within its basal plane with positions
relative to the central atom given as
$$[\begin{matrix} a\cos{(n\pi/3)}, & a\sin{(n\pi/3)}, & 0 \end{matrix}],$$
where $n=0\dots5$.
There are three other neighbors located above and three below in the adjacent
basal planes with relative site coordinates
$$[\frac{\sqrt{3}a}{3}\cos{(\pi/6 + 2\pi m/3)},\frac{\sqrt{3}a}{3}\sin{(\pi/6 + 2\pi m/3)}, \pm c/2],$$
where $m=0\dots2$  (see \Cref{fig:hcp_vacancy}).

Crystal sites in the middle basal plane are of the first type, and
those in the adjacent planes are of the second.

\FloatBarrier

The transition-rate matrix $\matr{A}(\vb k)$ of this example is a $2\times2$
matrix.
Its elements are compact in the variables $\alpha=k_xa/2$,
$\beta=k_ya\sqrt3/6$ and $\gamma=k_zc/2$
\begin{equation}
\label{eq:Lambda}
\begin{aligned}
	\matr{A}_{11}=\matr{A}_{22}&=-6W_a+2W_b\left(\cos2\alpha+2\cos\alpha\cos3\beta-3\right),\\
	\matr{A}_{12}=\matr{A}_{21}^{*}&=2W_a\cos\gamma\left(2e^{-i\beta}\cos\alpha+e^{2i\beta}\right).
\end{aligned}
\end{equation}

In this example, the determinant of the full transition-rate $2\times 2$ matrix can
be calculated directly.
However, to illustrate the general approach, the coarse-graining procedure
from \cref{subsec:coarse_graining} is applied.

\begin{figure}[ht]
	\centering
	\includegraphics[width=0.6\linewidth]{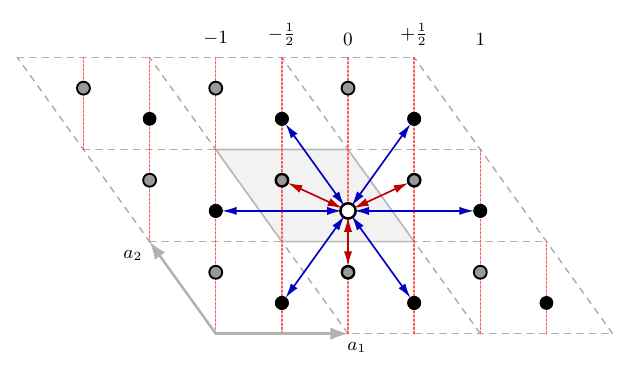}
	\caption{Projection of vacancy jump network on the basal plane of hcp
		lattice. Blue arrows indicate jumps within the basal plane ($W_b$); red
		arrows show interplanar jumps ($W_a$). The vertical red lines show the
		$(2\bar{1}\bar{1}0)$ planes, which are orthogonal to the transport direction
		$\hat{\boldsymbol\xi}=\langle2\bar{1}\bar{1}0\rangle$.
		Projections characterizing planes and expressed in lattice parameters $a$ are
		shown above each plane.}
	\label{fig:hcp_vacancy_basal}
\end{figure}

\Cref{fig:hcp_vacancy_basal} illustrates the coarse-graining procedure described in \cref{subsec:coarse_graining} for the hcp vacancy diffusion problem.
Red vertical lines indicate the $(2\bar{1}\bar{1}0)$ planes, which are orthogonal
to the transport direction $\hat{\boldsymbol\xi}=\langle2\bar{1}\bar{1}0\rangle$.
The projections $s_{\alpha}$ (\cref{eq:site-projection}) characterizing planes
relative to the transport direction and expressed in lattice parameters $a$ are shown above each plane
reachable with a single jump from the current vacancy position.

A vacancy has twelve nearest neighbors.
Six of them lie in the same basal plane and are reached at the rate $W_b$.
The other six lie in the adjacent basal planes above and below and are reached
at the rate $W_a$.
\Cref{fig:hcp_vacancy_basal} shows only the three interplanar jumps into one of
the adjacent planes.
The jumps into the other adjacent plane follow by reflection in the basal plane.

\FloatBarrier

The neighbors are distributed over the $(2\bar{1}\bar{1}0)$ planes with the
phase shifts $0$, $\pm\frac{1}{2}$ and $\pm 1$.
Two jumps at the rate $W_b$ lead to the planes with the shifts $\pm 1$, one to
each side.
Each of the planes with the shifts $\pm\frac{1}{2}$ is reached by two in-plane
jumps at the rate $W_b$ and two interplanar jumps at the rate $W_a$.
The remaining two interplanar jumps end in the plane with the shift $0$.
The jump phase shift is the difference between the plane shifts of the final
and the initial site.
The escape jumps from the site, with the total rate $6W_b + 6W_a$, carry no
phase shift.

The elements of the transition-rate $\matr{A}$ can be written as
\begin{equation}
\begin{aligned}
A_{11}
={}&
\underbrace{(-6W_a-6W_b)}_{\text{escape rate}}
\\
&\quad
+\underbrace{2W_b
\left[
\exp(-ik_xa/2)+\exp(ik_xa/2)
\right]}_{\text{income from 1NN planes}}
\\
&\quad
+\underbrace{W_b
\left[
\exp(-ik_xa)+\exp(ik_xa)
\right]}_{\text{income from 2NN planes}}
\\[2mm]
={}& -6W_a
+2W_b\left(\cos 2\theta+2\cos\theta-3\right),
\qquad
\theta\equiv\frac{k_xa}{2}.
\end{aligned}
	\label{eq:example-hcp-vac-A11}
\end{equation}

\begin{equation}
\begin{aligned}
A_{12}
={}&
\underbrace{2W_a}_{
	\substack{
		\text{income from the plane}\\
		\text{with zero phase shift}
	}
}
+
\underbrace{2W_a\left(\exp(-i k_x a/2) + \exp(+i k_x a/2)\right)}_
	{\substack{
		\text{income from the 1NN planes}\\
		\text{with phase shifts $\pm 1/2$}
	}
}
\\
={}&
2W_a(1+2\cos\theta)\,.
\end{aligned}
	\label{eq:example-hcp-vac-A12}
\end{equation}

The mirror symmetry of the hcp lattice ensures that complex exponents with
positive and negative signs are always paired and can be rewritten in terms of
cosine functions, so that the resulting matrix elements are real.

With the constructed reduced transition-rate matrix, calculating the diffusion
coefficient along the direction of the vector
$\hat{\boldsymbol\xi}=\langle2\bar{1}\bar{1}0\rangle$ is straightforward using
\cref{eq:D-xi-xi} and gives
\begin{equation}
	D_{11} = D_{22} = 2(3W_b + W_a)\left(\frac{a}{2}\right)^2\,.
	\label{eq:example-hcp-vac-D11}
\end{equation}

\begin{figure}
	\centering
	\includegraphics[width=0.6\linewidth]{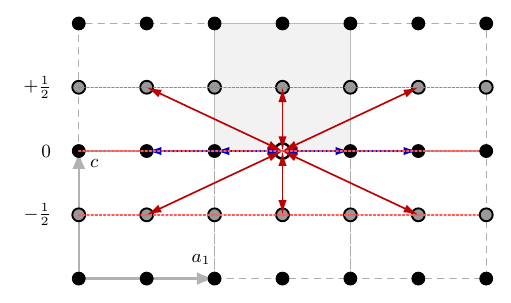}
	\caption{Projection of vacancy jump network on the prismatic I plane.
	Blue arrows indicate jumps within the basal plane ($W_b$); red
	arrows show interplanar jumps ($W_a$). The horizontal red dotted lines show
	the $(0002)$ planes, which are orthogonal to the transport direction
	$\hat{\boldsymbol\xi}=\langle0001\rangle$.
	Phase shifts associated with the jumps between planes and expressed in
	lattice parameters $c$ are shown left.}
	\label{fig:hcp_vacancy_c}
\end{figure}

For diffusion along $\hat{\boldsymbol\xi}=\langle0001\rangle$ matrix elements
can be deduced from the coarse-grained quotient jump network shown in
\Cref{fig:hcp_vacancy_c}.

Jumps into the central position come from the six NN in the same basal plane, with a transition rate $W_b$ and zero jump phase shift, and from the six NN in the adjacent basal planes, with a transition rate $W_a$ and jump phase shifts of $\mp 1/2$ for the jumps from the planes above and below, respectively.
The escape rates follow from the same jumps in opposite directions with the same transition rates and zero phase shifts.
$$A_{11} = \underbrace{6W_b}_{\substack{\text{income from the six}\\\text{zero-phase in-plane jumps}}} - \underbrace{(6W_a+6W_b)}_{\text{escape rate}} = -6W_a$$
Jumps within one basal plane do not contribute to the diffusion along the
$c$-axis, since they have zero phase shifts and are compensated by the escape rates.
This holds generally in the coarse-graining procedure for jumps within the same
plane and the same equivalence class.

$$A_{12} = 3W_a(\exp(-i k_z c/2) + \exp(+i k_z c/2)) = 6W_a\cos(\theta)$$

For the component along $c$, the reduced transition-rate matrix is likewise
$2\times2$, now as a function of $\theta = k_z(c/2)$, the phase of the $(0002)$ planes,
\begin{equation}
	\matr{A}'(\theta) =
	\begin{pmatrix}
		-6W_a & 6W_a\cos\theta \\
		6W_a\cos\theta & -6W_a
	\end{pmatrix},
\end{equation}
from which \cref{eq:D-xi-xi} gives
\begin{equation}
	D_{33} = \frac{3c^2}{4}W_a,
	\label{eq:example-hcp-vac-D33}
\end{equation}
where $c$ is the hcp lattice parameter along the $c$-axis.

The same coefficients follow from the Einstein--Smoluchowski equation for
uncorrelated jumps, $D=\sum_j l_j^2/\tau_j$, where $\tau_j$ is the residence
time of jump channel $j$ and $l_j$ its projection on the transport direction.
This derivation and the real-space solution for the chain of basal planes are
given in \cref{app:hcp-vacancy-check}.
Both routes reproduce \cref{eq:example-hcp-vac-D11} and
\cref{eq:example-hcp-vac-D33}.
For the ideal ratio $c/a = \sqrt{8/3}$ and $W_a = W_b = W$ both coefficients
are equal, $D_{11} = D_{33} = 2Wa^2$, as required by the isotropy of the ideal
hcp lattice.

The two basis sites A and B are related by symmetry, and the matrix can be
reduced further to $1\times1$.
Along $c$ they are related by the $6_3$ screw axis, which satisfies
\cref{eq:xi-preserving} and shifts the site by $c/2$ along the transport
direction.
Along $a$ they lie in the same plane and are related by a rotation or a mirror
that contains the transport direction.
In both cases $A_{12}=A_{21}$ is real, as shown above.
The sum $\tilde P_A+\tilde P_B$ then obeys a closed equation,
\begin{equation}
	\frac{d(\tilde P_A+\tilde P_B)}{dt} = (A_{11}+A_{12})\,(\tilde P_A+\tilde P_B),
\end{equation}
because the coefficients of $\tilde P_A$ and $\tilde P_B$ coincide.
The reduced element is $A'_{11}=A_{11}+A_{12}$.
The factor $1/2$ in $\matr{R}\matr{A}\matr{R}^{+}$ averages two equal numbers.
Along $c$, $A'_{11}=-6W_a(1-\cos\theta)$, and along $a$,
$A'_{11}=-4W_a(1-\cos\theta)+2W_b(\cos2\theta+2\cos\theta-3)$.
Both reproduce \cref{eq:example-hcp-vac-D11} and \cref{eq:example-hcp-vac-D33}.

The merge is exact along every direction that lies in a plane spanned by $c$
and one of the three axes $a$.
This includes both directions considered above.
In such a plane, the $c$-glide plane relates A and B and leaves the transport
direction unchanged.
Within the basal plane itself, the merge is exact only along
$\langle2\bar1\bar10\rangle$.
It fails along the other basal-plane directions.
As an example, take $\hat{\boldsymbol\xi}=\langle10\bar10\rangle$,
perpendicular to $a$.
The rotation by $30^\circ$ about $c$ would map $\langle2\bar1\bar10\rangle$
onto this direction, but it is not a symmetry operation of the hcp lattice.
The two directions therefore belong to different classes.
For $\vb k=(0,k,0)$ the matrix elements are
\begin{equation}
	A_{11}=A_{22}=-6W_a+4W_b(\cos3\beta-1),\qquad
	A_{12}=A_{21}^{*}=2W_a\left(2e^{-i\beta}+e^{2i\beta}\right),
\end{equation}
with $\beta=ka\sqrt3/6$.
No operation that satisfies \cref{eq:xi-preserving} relates A and B, and
$A_{12}$ is complex, $\mathrm{Im}\,A_{12}=2W_a(2\sin\beta-\sin2\beta)$.
For small $k$ this reduces to $2W_a\beta^3$.
The merge is therefore not lumpable, and for small $k$ the violation of
\cref{eq:lumpability} is of order $k^3$.
In the eigenvalue it enters in second order.
Here $\lambda_1(\vb k)$ denotes the same decay-rate eigenvalue as in
\cref{eq:LambdaDij}, equal to minus the eigenvalue of the reduced matrix
itself.
The reduced element $\tfrac12\sum_{ij}A_{ij}=A_{11}+\mathrm{Re}\,A_{12}$
gives an eigenvalue that differs from the exact
$\lambda_1=-A_{11}-|A_{12}|$ by $W_a(ka)^6/5184$ to leading order in $k$.
The term of order $k^2$ and the diffusion coefficient
$D_{11}=\tfrac12a^2(W_a+3W_b)$ are the same.
In the default mode \textit{SymDCT} keeps A and B separate along
$\langle10\bar10\rangle$, because no operation that satisfies
\cref{eq:xi-preserving} relates them.

The equal values of $D_{11}$ along both directions follow from the rank of
the diffusion tensor.
In the basal plane of a hexagonal crystal, every symmetric tensor of rank two
is isotropic.
The sixfold symmetry does not force tensors of higher rank to be isotropic.
Such tensors appear in the expansion of $\lambda_1(\vb k)$ in powers of $k$.
The terms of order $k^2$ and $k^4$ coincide along the two directions.
At order $k^6$ the coefficients differ: they are
$(W_a+33W_b)a^6/11520$ along $\langle2\bar1\bar10\rangle$ and
$-(W_a-27W_b)a^6/11520$ along $\langle10\bar10\rangle$.
The isotropy of diffusion in the basal plane is thus a property of the limit
$k\to0$.
It does not extend to the dispersion at finite $k$.

Unlike the examples below, this case was not treated in the original work of
Ishioka and Koiwa~\cite{ishioka85}.
The well-known closed-form analytical results presented above were used as a
validation reference for \textit{SymDCT}.

\subsection{Interstitial impurity diffusion in the bcc lattice}
\label{sec:example-bcc-interstitial}

\begin{figure}[H]
	\centering
	\includegraphics[width=0.7\linewidth]{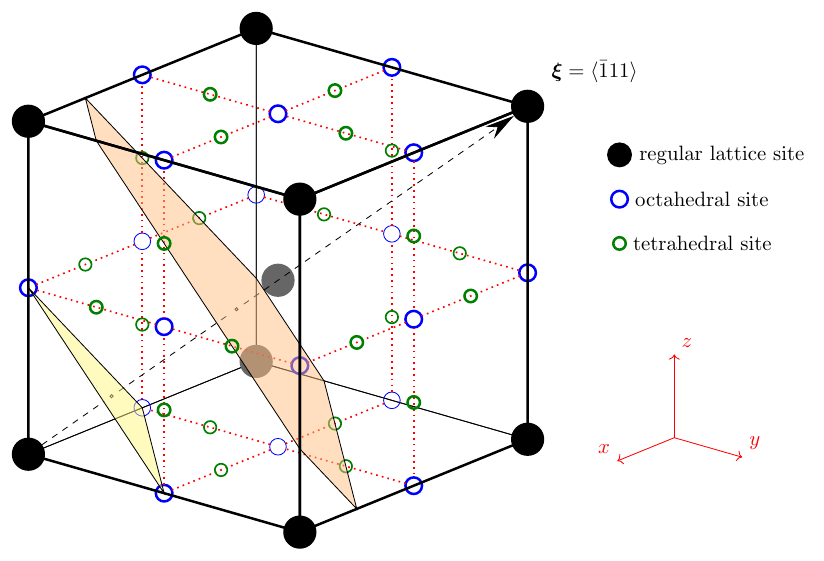}
	\caption{Conventional unit cell of a body-centered-cubic lattice (filled
	circles) with octahedral (blue open circles) and tetrahedral (green open
	circles) interstitial sites. The transport direction
	$\hat{\boldsymbol\xi}=\langle\bar{1}11\rangle$ is shown as a dashed arrow;
	the yellow and orange planes, orthogonal to it, pass through octahedral and
	tetrahedral sites respectively.}
	\label{fig:bcc_interstitial}
\end{figure}

As a second validation case, taken from the original work of Ishioka and
Koiwa~\cite{ishioka85}, consider interstitial impurity diffusion in a
body-centered-cubic (bcc) lattice (for example, hydrogen diffusion in niobium)
via tetrahedral (T) and octahedral (O) interstitial sites.
The primitive cell contains nine such sites, six T and three O
(\cref{fig:bcc_interstitial}). Only
nearest-neighbor jumps occur: each T site connects to two O and four T sites,
and each O site connects to four T sites, with no direct O--O jumps, giving
three distinct jump rates $W_{TT}$, $W_{TO}$, and $W_{OT}$.

\FloatBarrier

Choosing the transport direction $\hat{\boldsymbol\xi}$ along
$\langle\bar{1}11\rangle$ makes all T sites equivalent and all O sites
equivalent, so the reduced transition-rate matrix along this direction is
$2\times2$ and depends only on the phase $\theta$,
\begin{equation}
	\matr{A}'(\theta) =
	\begin{pmatrix}
		-4W_{OT} & 2W_{TO}\cos\theta \\
		4W_{OT}\cos\theta & -2W_{TO} + 2W_{TT}(\cos2\theta - 1)
	\end{pmatrix},
\end{equation}
from which \cref{eq:D-xi-xi} gives
\begin{equation}
	D_{\xi\xi} = \frac{a^2}{12}\,\frac{W_{OT}(W_{TO} + 2W_{TT})}{W_{TO} + 2W_{OT}},
	\label{eq:example-bcc-interstitial}
\end{equation}
with $a$ the bcc lattice parameter.

Along $\langle\bar111\rangle$ the operations that keep the direction are the
threefold rotations about it and the three mirror planes that contain it.
They relate the three O sites and, separately, the six T sites, and the
lumpability test confirms that the reduction is exact.
Other directions have fewer such operations and give more classes.
Along $\langle100\rangle$ the reduced matrix is $4\times4$ (two classes of O
sites and two of T sites), and along $\langle110\rangle$ it is $5\times5$ (two
classes of O sites and three of T sites).
All three matrices give the same $D_{\xi\xi}$,
\cref{eq:example-bcc-interstitial}.
This is the isotropy of a symmetric tensor of rank two in a cubic crystal.
It also checks the three reductions, which differ in size and in the matrix
elements.

The isotropy does not extend to the dispersion.
The expansion $\lambda_1(\vb k)=D_{\xi\xi}k^2-c_4(\hat{\boldsymbol\xi})k^4
+O(k^6)$ contains a tensor of rank four, which cubic symmetry does not force
to be isotropic.
It allows one anisotropy constant,
$c_4=c_4^{(0)}+B\,(\xi_x^4+\xi_y^4+\xi_z^4)$, where $\xi_x$, $\xi_y$, $\xi_z$
are the components of $\hat{\boldsymbol\xi}$ along the cubic axes.
The coefficients obtained from the three reduced matrices satisfy this
relation, with
\begin{equation}
	B=\frac{W_{TO}W_{OT}\,(W_{TO}+2W_{TT})}
	{288\,(W_{TO}+4W_{TT})(W_{TO}+2W_{OT})}\,a^4 .
\end{equation}
The in-plane isotropy of hcp in \cref{sec:example-hcp-vacancy} and the
isotropy of $D$ in the cubic lattice are therefore properties of the limit
$k\to0$.

\subsection{Interstitial impurity diffusion in the hcp lattice}
\label{sec:example-hcp-interstitial}

\begin{figure}[ht]
	\centering
	\includegraphics[width=0.55\linewidth]{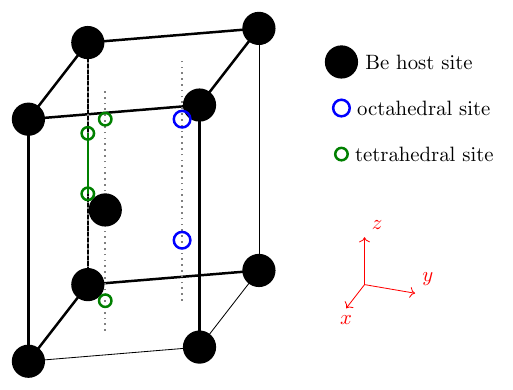}
	\caption{Primitive unit cell of the hcp lattice (filled circles: host
	sites) with octahedral (blue open circles) and tetrahedral (green open
	circles) interstitial sites, positioned along the three symmetry-distinct
	columns parallel to the $c$-axis.}
	\label{fig:hcp_OT_interstitial}
\end{figure}

As a third validation case, also taken from the original work of Ishioka and
Koiwa~\cite{ishioka85}, consider interstitial impurity diffusion in a
hexagonal-close-packed (hcp) lattice via tetrahedral (T) and octahedral (O)
interstitial sites (\cref{fig:hcp_OT_interstitial}). Unlike the bcc case, an O
site here has two nearest-neighbor O sites in addition to six nearest-neighbor
T sites, while a T site has one nearest-neighbor T site and three
nearest-neighbor O sites, giving four distinct jump rates: $W_{OO}$, $W_{TT}$,
$W_{TO}$, and $W_{OT}$.

For the hcp lattice, the diffusion tensor has two independent components:
perpendicular to the $c$-axis, $D_\perp$, and along it, $D_\parallel$.
Three transport directions are used.
Along $\langle2\bar1\bar10\rangle$, which is an $a$ axis in the basal plane,
the operations that keep the direction relate all O sites and, separately, all
T sites.
The reduced matrix is $2\times2$.
Along $\langle0001\rangle$ the two O sites of the cell form one class and the
four T sites form two classes, which gives a $3\times3$ matrix.
Along $\langle10\bar10\rangle$, perpendicular to an $a$ axis, the O sites again
form one class and the T sites two classes of two sites each, and the matrix
is $3\times3$.
For all three directions the lumpability test confirms that the reduction is
exact.

\FloatBarrier

For $D_\perp$ along $\langle2\bar1\bar10\rangle$ the reduced matrix depends on
the phase $\theta$,
\begin{equation}
	\matr{A}'(\theta) =
	\begin{pmatrix}
		-6W_{OT} & W_{TO}(1+2\cos\theta) \\
		2W_{OT}(1+2\cos\theta) & -3W_{TO}
	\end{pmatrix},
\end{equation}
from which \cref{eq:D-xi-xi} gives
\begin{equation}
	D_\perp = \frac{W_{TO}W_{OT}}{W_{TO}+2W_{OT}}\,a^2,
	\label{eq:example-hcp-interstitial-Dperp}
\end{equation}
with $a$ the hcp basal-plane lattice parameter.

For $D_\parallel$ (direction $\langle0001\rangle$), the $6_3$ screw axis parallel to $c$ passes through the O
sites and shifts them by $c/2$.
The period of the one-dimensional lattice becomes $c/2$.
The two O sites of the unit cell form one class, and the four T sites form two
classes.
This gives a $3\times3$ reduced matrix,
{\small
	\begin{equation}
		\matr{A}'(\theta) =
		\begin{pmatrix}
			2W_{OO}(\cos\theta-1) - 6W_{OT} & 3W_{TO} & 3W_{TO}e^{-i\theta} \\
			3W_{OT} & -(W_{TT}+3W_{TO}) & W_{TT} \\
			3W_{OT}e^{i\theta} & W_{TT} & -(W_{TT}+3W_{TO})
		\end{pmatrix},
	\end{equation}
}
from which \cref{eq:D-xi-xi} gives
\begin{equation}
	D_\parallel = \frac{W_{TO}(3W_{OO}W_{TO} + 2W_{OO}W_{TT} + 3W_{TT}W_{OT})}{4(2W_{TT}+3W_{TO})(W_{TO}+2W_{OT})}\,c^2,
	\label{eq:example-hcp-interstitial-Dpar}
\end{equation}
with $c$ the hcp out-of-plane lattice parameter.

The expressions \cref{eq:example-hcp-interstitial-Dperp} and
\cref{eq:example-hcp-interstitial-Dpar}, together with the matrices above,
coincide with Eqs.~(28)--(31) of Ishioka and Koiwa~\cite{ishioka85}.
Along $\langle10\bar10\rangle$ the reduced matrix is $3\times3$ and has
different elements.
It gives the same $D_\perp$,
\cref{eq:example-hcp-interstitial-Dperp}.
This is the isotropy of a symmetric tensor of rank two in the basal plane,
already seen in \cref{sec:example-hcp-vacancy}.

\section{Application to interstitial hydrogen in \texorpdfstring{Be$_{12}$Ti}{Be12Ti}}
\label{sec:be12ti-h}

The examples of \cref{sec:code-validation} can be solved by hand.
Interstitial hydrogen in Be$_{12}$Ti provides a network with seven site types
and ten jump types, which is beyond what can be derived by hand in reasonable time.
The case shows what the method delivers for a network of this size and where
the present implementation reaches its limits.
Solution energies and jump barriers are taken from the published work of
Bachurin, Stihl and Vladimirov~\cite{bachurin2021}.
That work contains no diffusion coefficient.
The example is illustrative.
It shows that a diffusion coefficient follows from such a set of barriers.

\subsection{Sites, jumps and rates}
\label{sec:be12ti-sites}

\paragraph{Sites}
Be$_{12}$Ti has the tetragonal structure of space group $I4/mmm$ (No.~139) with
lattice parameters $a=7.3245$~\AA{} and $c=4.1513$~\AA.
Hydrogen occupies seven symmetry-inequivalent interstitial sites, labelled A to
G in order of increasing solution energy~\cite{bachurin2021}.
\Cref{tab:be12ti-sites} lists the Wyckoff positions and the solution energies.

\begin{table}[ht]
	\centering
	\caption{Interstitial hydrogen sites in Be$_{12}$Ti.
	$n$ is the number of sites in the primitive cell.
	$E_\mathrm{s}$ is the solution energy~\cite{bachurin2021} and $\Delta E$ the
	energy relative to site A.}
	\label{tab:be12ti-sites}
	\begin{tabular}{lcccc}
		\hline
		Site & Wyckoff position & $n$ & $E_\mathrm{s}$ (eV) & $\Delta E$ (eV) \\
		\hline
		A & $2b$  & 1  & 0.445 & 0     \\
		B & $32o$ & 16 & 0.654 & 0.209 \\
		C & $16m$ & 8  & 0.763 & 0.318 \\
		D & $16l$ & 8  & 0.823 & 0.378 \\
		E & $16n$ & 8  & 0.856 & 0.411 \\
		F & $4d$  & 2  & 0.910 & 0.465 \\
		G & $16l$ & 8  & 1.184 & 0.739 \\
		\hline
	\end{tabular}
\end{table}

\paragraph{Jump types}
Ref.~\cite{bachurin2021} considers the ten jump types A--C, C--B1, B1--B2,
B1--D1, D1--D2, D1--G, G--B3, G--E1, E1--E2 and E1--F.
The numbers distinguish equivalent sites that are connected in different
directions.
The barriers for the forward and backward jumps connecting different site types
are different.
Those connecting equivalent sites (B1-B2, D1-D2, and E1-E2) have one barrier
each, leaving 17 directed rates in total.

The jump network is built from the idealized site positions of the structure
file supplied with the code.
The coordinates are chosen as multiples of $1/24$, which avoids the rounding errors that accumulate in long fractions of the symbolic expressions.
The diffusion coefficient is independent of the positions of the sites within the cell (intracell-position independence, \cref{app:fourier_transform}).
The positions can therefore be shifted freely as long as the site classes, the connectivity of the jump network and the lattice translations of its cycles are preserved.
The shift used here keeps the symmetry $I4/mmm$ exact.
Sites of one class stay equivalent and remain in the same planes perpendicular to the transport direction.

\Cref{tab:be12ti-jumps} lists the migration energies and the distances in this
network.
DFT calculations give the saddle-point energy directly, but only the migration barriers are usually published.
Their rounding leads to deviations from detailed balance.
The saddle-point energy $E_\mathrm{sp}$ is therefore calculated as the mean of the energies obtained from the forward and the reverse barrier.
The migration energies of the table are $E_\mathrm{sp}-E_i$ and $E_\mathrm{sp}-E_j$ for the forward and the reverse jump.
The G-B jump, with a length of 1.47~\AA{}, was not considered in the
original publication~\cite{bachurin2021}, and it is excluded from
\cref{tab:be12ti-jumps}.
The G-B3 jump shown in the table has a length of 1.63~\AA{}.

\begin{table}[ht]
	\centering
	\caption{Various jump types of interstitial hydrogen in Be$_{12}$Ti from
	\cite{bachurin2021}.
	$d$ is the jump length.
	$E_\mathrm{m}$ and the reverse barrier are the migration energies used for the jump rates.
	$E_\mathrm{sp}$ is the saddle-point energy.}
	\label{tab:be12ti-jumps}
	\vspace{2mm}
	\begin{tabular}{lcccc}
		\hline
		Jump & $d$ (\AA) & $E_\mathrm{m}$ (eV) & reverse (eV) & $E_\mathrm{sp}$ (eV) \\
		\hline
		A$\to$C    & 1.66 & 0.479 & 0.161 & 0.924 \\
		C$\to$B1   & 1.15 & 0.081 & 0.190 & 0.844 \\
		B1--B2     & 0.61 & 0.040 & --    & 0.694 \\
		B1$\to$D1  & 0.97 & 0.190 & 0.021 & 0.844 \\
		D1--D2     & 0.86 & 0.100 & --    & 0.923 \\
		D1$\to$G   & 1.26 & 0.436 & 0.075 & 1.259 \\
		G$\to$B3   & 1.63 & 0.040 & 0.570 & 1.224 \\
		G$\to$E1   & 1.22 & 0.041 & 0.369 & 1.225 \\
		E1--E2     & 1.04 & 0.060 & --    & 0.916 \\
		E1$\to$F   & 0.80 & 0.087 & 0.033 & 0.943 \\
		\hline
	\end{tabular}
\end{table}

\paragraph{Rate model}
The jump rate $W_{ij}$ from site $i$ to site $j$ is
\begin{equation}
	W_{ij}=\nu_0\exp\left[-\frac{E_\mathrm{m}(i\to j)}{k_\mathrm{B}T}\right],
\end{equation}
where $E_\mathrm{m}(i\to j)=E_\mathrm{sp}-E_i$ is the migration energy of the jump from site $i$
to site $j$ and $\nu_0=10^{13}~\mathrm{s^{-1}}$ is the attempt frequency common
to all jumps.
Zero-point corrections and jump-specific prefactors are neglected.
This choice serves the illustration of the method only, while the physical
rates may differ.
\paragraph{Jump conductances}
Diffusion on the network of sites is analogous to the current in a network of resistors~\cite{doyle1984}.
By this analogy, the jump from site $i$ to site $j$ is a bond with the conductance $g_{ij}=\pi_iW_{ij}$, the inverse of its resistance.
The conductance $g_{ij}$ is the equilibrium flux of particles from site $i$ to site $j$.
Here $\pi_i=\exp(-E_i/k_\mathrm{B}T)/Z$ is the equilibrium occupation of site $i$, normalized to unity in the unit cell by $Z=\sum_i n_i\exp(-E_i/k_\mathrm{B}T)$, where $n_i$ is the number of sites of type $i$ in the primitive cell (\cref{tab:be12ti-sites}).
Detailed balance makes the conductance symmetric, $g_{ij}=\pi_jW_{ji}=g_{ji}=\nu_0\exp(-E_\mathrm{sp}/k_\mathrm{B}T)/Z$, with $E_\mathrm{sp}$ the saddle-point energy.
The local concentration relative to $\pi_i$ plays the role of the
electrical potential, and $D$ is proportional to the effective conductance of
the network per unit cell.

This corresponds to the Einstein--Smoluchowski relation $D=\langle\Delta x^{2}\rangle/2\tau$ for the walk coarse-grained to the unit cells, with the mean waiting time $\tau$ between successive jumps.
All jumps of this example connect neighboring cells, so that $\langle\Delta x^{2}\rangle=c^{2}$ and the effective conductance is the rate $1/2\tau$ of the jump to one of the two neighbors.

\subsection{Symbolic solution and its limits}
\label{sec:be12ti-solution}

The 17 directed rates enter as independent symbols.
The primitive cell of the body-centred lattice contains 51 hydrogen sites.
Merging the sites that are equivalent under the operations preserving the transport direction
reduces the transition matrices for diffusion along $[001]$ and along $[100]$ to the
sizes $10\times10$ and $19\times19$, and the lumpability test confirms that both reductions are exact.
The closed-form expression for $D_{cc}$ was obtained in 1.5\,s with Mathematica 14.3.0 on an Apple-silicon Mac and contains
68 terms in the numerator and 291 in the denominator, and the expression for $D_{aa}$ was obtained in 23\,min and
contains 768 and 7373 terms.
The SymPy solver of Stage~3 did not finish within three minutes for the $10\times10$ matrix.
The Wolfram Language script \texttt{solve\_dc.wls} supplied with the code replaces Stage~3 in this case and evaluates the same determinant expression for the matrix exported by Stage~2.
The expression for $D_{cc}$ contains 15 of the 17 rates and does not depend on the rates of the B--B and D--D jumps.
The expression for $D_{aa}$ contains 16 rates and does not depend on the rate of the E--E jump.
A numerical solution of the master equation on the full network of 51 sites,
obtained by perturbation theory in the wave vector (script
\texttt{dc\_numeric\_published.py} in the example folder), reproduces both
expressions to a relative deviation below $10^{-9}$ for random rates.

\paragraph{Conductance form}
Analytical expression allows further simplifications of the diffusion coefficient.
For rates with detailed balance, the expression for $D_{cc}$ can be rewritten as
a series-parallel combination of the jump conductances $g_{ij}$.
With
\begin{align}
	s &= \left(\frac{1}{g_\mathrm{BC}}+\frac{2}{g_\mathrm{AC}}\right)^{-1},\\
	C_\mathrm{E} &= \left(\frac{1}{g_\mathrm{EG}+g_\mathrm{EE}}+\frac{2}{g_\mathrm{EF}}\right)^{-1},\\
	C_\mathrm{B} &= 4\left(\frac{1}{g_\mathrm{BD}}+\frac{1}{g_\mathrm{BG}+s}\right)^{-1}
\end{align}
the diffusion coefficient is
\begin{equation}
	D_{cc}=c^{2}\,(C_\mathrm{E}+C_\mathrm{B}),
\end{equation}
where $c$ is the lattice parameter along the transport direction.
This form agrees with the Mathematica expression and with the numerical solution on the full network to a relative deviation below $10^{-9}$,
for random conductances and for the rate set of this section.
The short form is hidden in the expanded expression of 68 and 291 terms and becomes visible after the substitution of the jump conductances.
Such simplification requires the result in analytical form.
The expression for $D_{aa}$ contains a bridge of four sites and does not reduce to a series-parallel form.
Successive elimination of the eight node unknowns of the conductance network
with deferred division gives an evaluation program of 106 definitions and 268
operations.
The program is listed in the example folder (file \texttt{dc\_aa\_program.txt})
and evaluates $D_{aa}$ without expanding the 768 and 7373 terms.

\subsection{Diffusion coefficients}
\label{sec:be12ti-D}

\begin{figure}[ht]
	\centering
	\includegraphics[width=0.6\linewidth]{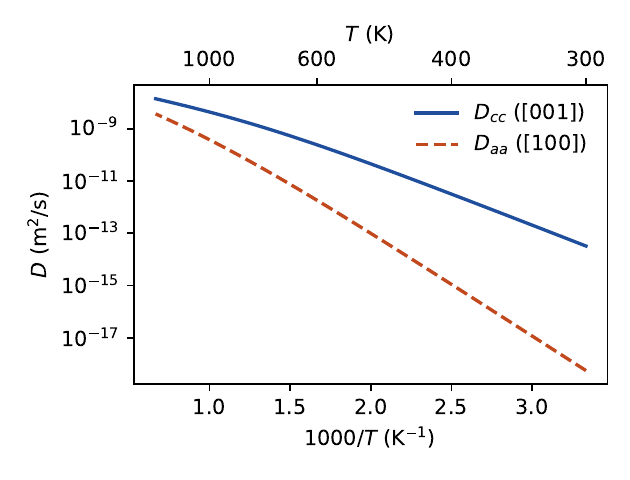}
	\caption{Diffusion coefficients of hydrogen in Be$_{12}$Ti along $[001]$ and $[100]$ from the published barriers
	of Ref.~\cite{bachurin2021} with $\nu_0=10^{13}~\mathrm{s^{-1}}$.}
	\label{fig:be12ti-arrhenius}
\end{figure}

\Cref{fig:be12ti-arrhenius} shows $D_{aa}$ and $D_{cc}$ between 300 and 1500~K for the rate set of \cref{sec:be12ti-sites}.
Diffusion along $[001]$ is faster than along $[100]$ at all temperatures.
The ratio $D_{cc}/D_{aa}$ is $6\times10^{4}$ at 300~K and 11 at 1000~K.
At 1000~K, $D_{cc}=4.3\times10^{-9}~\mathrm{m^2/s}$ and $D_{aa}=3.8\times10^{-10}~\mathrm{m^2/s}$.
The effective activation energy decreases with temperature, from 0.47 to 0.32~eV for $D_{cc}$ and from 0.78 to 0.62~eV for $D_{aa}$
between the ranges 300--500~K and 800--1500~K.

The example uses published barriers.
Refined first-principles rates are reported separately.

\section{Summary and outlook}
\label{sec:Summary}

\textit{SymDCT} automates the Ishioka--Koiwa construction and reduction of
the transition-rate matrix for diffusion in non-Bravais lattices.
It replaces error-prone manual derivation with a symbolic pipeline that separates
jump-network topology from atomic-scale energetics.
In doing so, it closes a gap that likely limited the method's practical
adoption. Ishioka and Koiwa derive the real-space reduction of the jump
network onto planes and symmetry-equivalent sublattices explicitly.
They apply the same reduced rates directly to the Fourier-transformed matrix
without explaining what its nodes and edges represent in reciprocal space.
\Cref{subsec:coarse_graining} supplies that missing interpretation. The
pipeline then automates the resulting construction, so only real-space
atomic coordinates need to be supplied.
The resulting closed-form expressions for $D_{ij}(W_i)$ depend only on crystal
symmetry and transport direction. Thus, a single derivation covers any
diffusing species or set of jump rates sharing the same jump-network
topology. The three validation examples in \cref{sec:code-validation}
reproduce the corresponding published or independently derived results,
supporting the correctness of the implementation.

A closed-form expression extends what can be done with a diffusion
coefficient.
Once obtained, $D_{ij}(W_i)$ can be re-evaluated quickly at any temperature or
crystallographic direction, whereas akMC or MD estimates require a new
simulation for each parameter change and are specific to the single condition
simulated. The same closed form supports
perturbation approximations for complex jump networks or for the
linear-response drift velocity under an applied external field, and
sensitivity analysis of the diffusion coefficient with respect to
individual jump-rate parameters, all by direct symbolic
differentiation.
An analytical expression, even a very complex one, remains open to further
analytical work. It can be simplified where the structure of the
network allows, and it can be treated by perturbation theory in the small parameters
of the problem. In the Be$_{12}$Ti--H example of \cref{sec:be12ti-h}, the closed form
for $D_{cc}$ reduces to a few series-parallel combinations of jump conductances, and
each term acquires a physical meaning that a numerical solution of the master
equation does not provide.

The main practical limitation is computational. Symbolic determinant
expansion scales combinatorially with the matrix size and with the number of
distinct jump rates, which limits the symbolic step on standard desktop
hardware (\cref{sec:Implementation}). This limitation originates in the
underlying SymPy symbolic engine, and larger systems remain accessible in
principle through high-performance computing or a faster symbolic backend, for which a Wolfram Language script is supplied with the package.

The gap between atomic-scale kinetic data
and the closed-form, tempera\-ture- and field-dependent diffusion
coefficients required by higher-scale and continuum models is precisely
what the topology/energetics separation underlying \textit{SymDCT} is
designed to bridge. Natural extensions in this direction include coupling
\textit{SymDCT} to DFT or machine-learned-potential workflows for
automated high-throughput screening of diffusion coefficients across
candidate materials, and applying the same symbolic reduction to jump
networks with internal site degrees of freedom, such as defect complexes
with several distinct orientations.

%% The Appendices part is started with the command \appendix;
%% appendix sections are then done as normal sections
%% \appendix

%% \section{}
%% \label{}
\appendix
\crefalias{section}{appendix}

\section{Fourier transform of master equation for diffusion on non-Bravais lattices}
\label{app:fourier_transform}
Starting from the master equation \cref{eq:master} and the Fourier
transform \cref{eq:Fourier} defined in the main text, this appendix derives
the matrix form of the Fourier-transformed master equation.

Taking the time derivative of \cref{eq:Fourier} and interchanging summation
and differentiation
\begin{equation}
	\frac{\partial \tilde{P}_{\alpha}(\vb{k},t)}{\partial t} = \sum_{\vb{l}} e^{-i\vb{k}\cdot \vb{R}_{\alpha}(\vb{l})} \frac{d P_{\alpha}(\vb{l},t)}{dt}\,.
\label{eq:dPtilde_dt_initial_multi}
\end{equation}
Substituting the master equation \cref{eq:master} into \cref{eq:dPtilde_dt_initial_multi} splits the resulting sum into contributions from the gain and loss terms.

The contribution from the gain term to $\frac{\partial \tilde{P}_{\alpha}(\vb{k},t)}{\partial t}$ is given by
\begin{equation}
	\tilde{\mathcal{G}}_{\alpha}(\vb{k},t) = \sum_{\vb{l}} e^{-i\vb{k}\cdot \vb{R}_{\alpha}(\vb{l})} \sum_{\vb{l}',\beta} W_{\beta\alpha}\left(\vb{h}_{\beta\alpha}(\vb{l}'-\vb{l})\right) P_{\beta}(\vb{l}',t)\,.
\end{equation}

Let $\vb{j} = \vb{l}'-\vb{l}$. 
Substituting $\vb{R}_{\alpha}(\vb{l}) = \vb{h}_{\beta\alpha}(\vb{j}) + \vb{R}_{\beta}(\vb{l}')$ and interchanging order of summation
\begin{align}
\tilde{\mathcal{G}}_{\alpha}(\vb{k},t) &= \sum_{\beta} \sum_{\vb{j},\vb{l}'} e^{-i\vb{k}\cdot \left(\vb{h}_{\beta\alpha}(\vb{j}) + \vb{R}_{\beta}(\vb{l}')\right)} W_{\beta\alpha}\left(\vb{h}_{\beta\alpha}(\vb{j})\right) P_{\beta}(\vb{l}',t) \\
		&= \sum_{\beta} \left( \sum_{\vb{j}} W_{\beta\alpha}(\vb{h}_{\beta\alpha}(\vb{j})) e^{-i\vb{k}\cdot\vb{h}_{\beta\alpha}(\vb{j}) } \right) \left( \sum_{\vb{l}'} e^{-i\vb{k}\cdot \vb{R}_{\beta}(\vb{l}')} P_{\beta}(\vb{l}',t) \right)\,.
\end{align}
The sum in second parenthesis is $\tilde{P}_{\beta}(\vb{k},t)$.
The sum over $\vb{j}$ in the first parentheses covers all possible cell displacements $\vb{l}'-\vb{l}$.
It can be viewed as a sum over all jump vectors $\vb{h}$ connecting basis sites $\beta$ and $\alpha$, regardless of the unit cell.
For displacements without such a jump the transition rate is zero.

Accounting for these considerations, the Fourier transformed spatial transition rate coefficient $w_{\beta\alpha}(\vb{k})$\footnote{Also known as a structure or characteristic function \cite{haus1987263}.} is defined by
\begin{equation}
w_{\beta\alpha}(\vb{k}) =  
\sum_{\vb{h}_{\beta\alpha}} W_{\beta\alpha}(\vb{h}_{\beta\alpha}) e^{-i\vb{k}\cdot\vb{h}_{\beta\alpha}}\,.
\label{eq:ft_W_ba_specific}
\end{equation}

The gain term contribution becomes
\begin{equation}
\tilde{\mathcal{G}}_{\alpha}(\vb{k},t) = \sum_{\beta=1}^{N_s} w_{\beta\alpha}(\vb{k}) \tilde{P}_{\beta}(\vb{k},t)\,.
\label{eq:Gain_final_specific}
\end{equation}

The contribution from the loss part of the master equation to $\frac{\partial \tilde{P}_{\alpha}(\vb{k},t)}{\partial t}$ is
\begin{equation}
	\tilde{\mathcal{L}}_{\alpha}(\vb{k},t) = - \sum_{\vb{l}} e^{-i\vb{k}\cdot \vb{R}_{\alpha}(\vb{l})} \sum_{\vb{l}',\beta} W_{\alpha\beta}\left(\vb{h}_{\alpha\beta}(\vb{l}-\vb{l}')\right) P_{\alpha}(\vb{l},t)\,.
\end{equation}

Factoring $P_{\alpha}(\vb{l},t)$ from the inner sum
\begin{equation}
	\tilde{\mathcal{L}}_{\alpha}(\vb{k},t) = - \left(
	\sum_{\vb{l}} e^{-i\vb{k}\cdot \vb{R}_{\alpha}(\vb{l})} P_{\alpha}(\vb{l},t) 
	\right)
	\left( 
	\sum_{\vb{l}',\beta} W_{\alpha\beta}\left(\vb{h}_{\alpha\beta}(\vb{l}-\vb{l}')\right) 
	\right)\,.
\end{equation}
The sum in in the second set of parentheses is the total rate of jumping from
site $(\alpha,\vb{l})$ to any other site $(\beta,\vb{l}')$.
This escape rate from any basis site $\alpha$ is denoted by $w_{\alpha}$
\begin{equation}
	w_{\alpha} = \sum_{\beta}\sum_{\vb{h}_{\alpha\beta}} W_{\alpha\beta}(\vb{h}_{\alpha\beta}) = \sum_{\beta} w_{\alpha \beta}(\vb{k} = \vb{0})\,.
\label{eq:total_outgoing_rate_w_alpha}
\end{equation}
The sum over $\vb{h}_{\alpha\beta}$ covers all possible jumps from basis site $\alpha$ to the basis site $\beta$.
The loss term contribution becomes
\begin{equation}
\tilde{\mathcal{L}}_{\alpha}(\vb{k},t) = - w_{\alpha} \tilde{P}_{\alpha}(\vb{k},t)\,.
\label{eq:Loss_final_specific}
\end{equation}

Combining the gain \cref{eq:Gain_final_specific} and loss \cref{eq:Loss_final_specific} contributions together gives
\begin{equation}
\frac{\partial \tilde{P}_{\alpha}(\vb{k},t)}{\partial t} = \sum_{\beta=1}^{N_s} w_{\beta\alpha}(\vb{k}) \tilde{P}_{\beta}(\vb{k},t) - w_{\alpha} \tilde{P}_{\alpha}(\vb{k},t)\,.
\label{eq:master_equation_Ptilde_intermediate_specific}
\end{equation}

The transformation decouples the direct dependence on cell indices $\vb{l}$, resulting in a system of equations coupled only through basis site indices for each wavevector $\vb{k}$.

Let $\mathbf{\tilde{P}}(\vb{k},t)$ be a column vector with components $\tilde{P}_{\alpha}(\vb{k},t)$, while the matrix elements of $\mathbf{A}(\vb{k})$ are given by
\begin{equation}
A_{\alpha\beta}(\vb{k}) = w_{\beta\alpha}(\vb{k}) - \delta_{\alpha\beta} \cdot w_{\alpha}\,,
\label{eq:Matrix_A_elements_specific}
\end{equation}
where $\delta_{\alpha\beta}$ is the Kronecker delta. 
The first term in this expression is the gain in probability to find the diffusing particle on the basis site $\alpha$ due to all possible jumps from site $\beta$ to site $\alpha$.
The second term is the rate of escape from the basis site $\alpha$ due to all possible jumps to any other basis site.

With these definitions, this system of equations can be written in matrix form
\begin{equation}
	\frac{\partial \mathbf{\tilde{P}}(\vb{k},t)}{\partial t} = \mathbf{A}(\vb{k}) \, \mathbf{\tilde{P}}(\vb{k},t)\,.
\label{master_matrix}
\end{equation}

\paragraph{Independence of the diffusion tensor from the positions $\vb r_\alpha$}
The constant phase shifts $\vb r_\alpha$ are retained in \cref{eq:Fourier} so that the jump vectors can be reconstructed completely.
The diffusion tensor must nevertheless remain the same when the sites are moved within the cell with the jump network unchanged, that is with the same jump rates, the same connectivity and the same lattice translations of every jump.
To show this, let the positions change to $\vb r_\alpha+\Delta\vb r_\alpha$.
The jump vector $\vb h_{\beta\alpha}=\vb R_\alpha(\vb l)-\vb R_\beta(\vb l')$ then changes by $\Delta\vb r_\alpha-\Delta\vb r_\beta$, and
\begin{equation}
	w_{\beta\alpha}(\vb k)\to w_{\beta\alpha}(\vb k)\,e^{-i\vb k\cdot(\Delta\vb r_\alpha-\Delta\vb r_\beta)},
\end{equation}
while the diagonal elements $w_\alpha$ stay unchanged.
In matrix form this is a gauge transformation
\begin{equation}
	\mathbf A(\vb k)\to\mathbf U(\vb k)\,\mathbf A(\vb k)\,\mathbf U^{\dagger}(\vb k),\qquad
	U_{\alpha\beta}=\delta_{\alpha\beta}\,e^{-i\vb k\cdot\Delta\vb r_\alpha}.
\end{equation}
The determinant of $\mathbf A(\vb k)$ is invariant for every $\vb k$, and $\mathbf U(\vb 0)=\mathbf I$ leaves $\mathbf B$ unchanged.
The diffusion tensor follows from $\det\mathbf A$ and $\det\mathbf B$ and is therefore the same for all $\Delta\vb r_\alpha$.

The same conclusion follows from the structure of the determinant.
Its phase factors belong to closed cycles of jumps, as follows from the Leibniz expansion (\cref{eq:leibniz-determinant}).
A closed cycle returns to the starting basis site in a translated cell, so the jump vectors along it add up to a lattice translation (\cref{eq:cycle-lattice-translation}).
The positions $\Delta\vb r_\alpha$ of the intermediate sites cancel pairwise in this sum.
The phases contain only lattice translations.
If a screw axis or a glide plane merges sites and shortens the period of the reduced description, the sum is a translation by the shortened period, which corresponds to an integer multiple of $1/n$ for $N$ in \cref{eq:cycle-displacement-planes}.

\section{Transition rate matrix symmetrization}
\label{app:symmetrization}
This appendix derives the reciprocity of the rescaled jump rates and shows that a similarity transformation with the equilibrium occupation probabilities makes the transition-rate matrix Hermitian for every wavevector.
It also gives the harmonic transition-state-theory jump rates that satisfy detailed balance.

For any stationary distribution, the RHS of  \cref{eq:master}, representing net flux, should be equal to zero.
This condition can be satisfied, in particular, if the \textit{detailed local balance} between basis sites holds.
Then the flux of particles from site $(\beta, \vb{l}')$ to site $(\alpha, \vb{l})$ equals the backward one
\begin{equation}
	\pi_{\beta} W_{\beta\alpha}(\vb{h}) = \pi_{\alpha} W_{\alpha\beta}(-\vb{h}) .
	\label{eq:DB}
\end{equation}

Assume that tracer diffusion occurs in a system in thermal equilibrium with a heat bath at a fixed temperature $T$. Thermodynamics implies that for such a system the probability of finding a tracer at each basis site is given by the Boltzmann distribution
\begin{equation}
	\pi_{\alpha} = \frac{1}{Z} \exp(-\frac{f_{\alpha}} {k_B T}) ,
	\label{eq:Boltzmann}
\end{equation}
where $f_{\alpha}=\varepsilon_{\alpha}+f_{vib,\alpha}$ is the free energy of the tracer at the basis site $\alpha$.
It is the sum of the solution energy $\varepsilon_{\alpha}$ and the vibrational contribution $f_{vib,\alpha}$ given below.
$Z$ is the normalization factor, also known as a partition function.

Substituting the equilibrium probability given by \cref{eq:Boltzmann} into \cref{eq:DB} one obtains a condition on the jump rates $W$
\begin{equation}
	\frac{W_{\beta\alpha}(\vb{h})} {W_{\alpha\beta}(-\vb{h})} 
	= \frac{\pi_{\alpha}} {\pi_{\beta}} 
	= \exp(-\frac{(f_{\alpha} - f_{\beta})} {k_B T})\,.
	\label{eq:condition}
\end{equation}

%% ========================
Harmonic transition state theory~\cite{VINEYARD1957121} gives the tracer jump rate in the Arrhenius form
\begin{equation}
	W_{\alpha\beta}(\vb{h}) = \nu^{*}_{\alpha\beta} \exp(- \frac{\varepsilon_{\alpha\beta}^{sp}(\vb{h}) - \varepsilon_{\alpha}}{k_BT}),
	\qquad
	\nu^{*}_{\alpha\beta} = \frac{\prod_{i=1}^{3N} \nu_{\alpha,i}}{\prod_{i=1}^{3N-1} \nu_{\alpha\beta,i}^{sp}} ,
	\label{eq:JF}
\end{equation}
where $\varepsilon_{\alpha\beta}^{sp}(\vb{h})$ denotes a saddle point energy
for the tracer jump between basis sites $\alpha$ and $\beta$, which should
be characterized additionally by the jump length $\vb{h}$ if multiple jumps
between these basis sites exist. $\{\nu_{\alpha,i}\}$ are the $3N$ normal-mode frequencies
of the system with the tracer at the minimum $\alpha$, and $\{\nu_{\alpha\beta,i}^{sp}\}$ are
the $3N-1$ real normal-mode frequencies at the saddle point.
Expressed through the free energies $f_{\alpha}=\varepsilon_{\alpha}+f_{vib,\alpha}$ of the minimum and
$f^{sp}_{\alpha\beta}=\varepsilon^{sp}_{\alpha\beta}+f^{sp}_{vib,\alpha\beta}$ of the saddle point,
the same rate takes the Eyring form~\cite{Eyring1935}
\begin{equation}
	W_{\alpha\beta}(\vb{h}) = \frac{k_BT}{h}\exp\!\left(- \frac{f_{\alpha\beta}^{sp}(\vb{h}) - f_{\alpha}}{k_BT}\right).
	\label{eq:JF_free}
\end{equation}
Here $f_{vib,\alpha}=k_BT\sum_i\ln(h\nu_{\alpha,i}/k_BT)$ and $f^{sp}_{vib,\alpha\beta}=k_BT\sum_i\ln(h\nu^{sp}_{\alpha\beta,i}/k_BT)$.
%% ========================

Multiplying both sides of \cref{eq:DB} with $(\pi_{\alpha} \pi_{\beta})^{-1/2}$ gives the
reciprocity
\begin{equation}
	\overline{W}_{\beta\alpha}(\vb h) = \overline{W}_{\alpha\beta}(-\vb h)
	\label{eq:Wbar_reciprocity}
\end{equation}
for the rescaled jump rate
\begin{equation}
	\overline{W}_{\alpha\beta}(\vb h) \equiv \pi_{\alpha}^{1/2} W_{\alpha\beta}(\vb h) \pi_{\beta}^{-1/2} .
	\label{eq:Wbar_def}
\end{equation}
Reversing the order of the indices also reverses the sign of the jump vector.
Hence the reciprocity relates $\overline{\matr W}$ at $\vb h$ to its transpose at $-\vb h$.

Using \cref{eq:Wbar_def} and \cref{eq:JF_free}, $\overline{\matr{W}}$ follows as
\begin{align}
	\overline{W}_{\alpha\beta}(\vb h) &= \exp(-\frac{f_{\alpha}}{2k_BT}) \,
     \frac{k_BT}{h}\exp(- \frac{f_{\alpha\beta}^{sp}(\vb h) - f_{\alpha}}{k_BT})
	 \exp(\frac{f_{\beta}}{2k_BT})\\
	&= \frac{k_BT}{h}\exp(- \frac{f_{\alpha\beta}^{sp}(\vb h) - (f_{\alpha} + f_{\beta} )/2}{k_BT}).
\end{align} 

The same result follows from the jump conductance
$g_{\alpha\beta}(\vb h)\equiv\pi_\alpha W_{\alpha\beta}(\vb h)$, the equilibrium
flux through the graph edge between sites $\alpha$ and
$\beta$ connected by the jump.
Detailed balance \cref{eq:DB} states $g_{\beta\alpha}(\vb h)=g_{\alpha\beta}(-\vb h)$.
With \cref{eq:Boltzmann} and \cref{eq:JF_free} the conductance becomes
\begin{equation}
	g_{\alpha\beta}(\vb h) = \frac{k_BT}{hZ}\exp(-\frac{f_{\alpha\beta}^{sp}(\vb h)}{k_BT}),
\end{equation}
so that it depends on the saddle point only, and
$\overline{W}_{\alpha\beta}(\vb h)=g_{\alpha\beta}(\vb h)/\sqrt{\pi_\alpha\pi_\beta}$.

This reciprocity (and, as shown below, the Hermiticity of the rescaled
transition-rate matrix) stems from selecting an arithmetic average of
both solution Gibbs energies as the reference energy for a respective
jump.

The reciprocity \cref{eq:Wbar_reciprocity} extends from a single jump to
every wavevector $\vb k$. Fourier transforming $\overline{\matr W}$ exactly
as in \cref{app:fourier_transform}, define
\begin{equation}
	\overline w_{\beta\alpha}(\vb k) \equiv \sum_{\vb h} \overline{W}_{\beta\alpha}(\vb h)\, e^{-i\vb k\cdot\vb h} .
	\label{eq:wbar_k}
\end{equation}
Taking the complex conjugate and using \cref{eq:Wbar_reciprocity},
\begin{equation}
	\begin{aligned}
	\overline w_{\beta\alpha}(\vb k)^{*}
	&= \sum_{\vb h}\overline{W}_{\beta\alpha}(\vb h)\, e^{i\vb k\cdot\vb h}
	= \sum_{\vb h}\overline{W}_{\alpha\beta}(-\vb h)\, e^{i\vb k\cdot\vb h}\\
	&= \sum_{\vb h}\overline{W}_{\alpha\beta}(\vb h)\, e^{-i\vb k\cdot\vb h}
	= \overline w_{\alpha\beta}(\vb k),
	\end{aligned}
	\label{eq:wbar_hermitian}
\end{equation}
where the last equality relabels $\vb h\to-\vb h$ in the sum, which runs
over a set of jump vectors symmetric under this relabeling. Since the
escape rate $w_\alpha$ (\cref{eq:total_outgoing_rate_w_alpha}) is real,
\cref{eq:wbar_hermitian} carries over directly to the matrix built from it
below.

The equation \cref{eq:LF} can be written in the vector-matrix form
\begin{equation}
	\matr{A}(\vb k)\,\vb*{p}(\vb k) = -\lambda(\vb k) \vb*{p}(\vb k)\,,
	\label{eq:matr_form}
\end{equation}
which means that vector $\vb*{p}(\vb k)$ is a right eigenvector of the
matrix $\matr{A}(\vb k)$, the same eigenvector introduced in \cref{eq:LF}.
At $\vb k=\vb 0$ and $\lambda=0$, $\vb*{p}(\vb 0)$ reduces to the
equilibrium occupation vector $\boldsymbol\pi$, the right null eigenvector
already identified in \cref{sec:Background}. Rescaling uses the same
$\vb k$-independent diagonal matrix built from the equilibrium
distribution,
\begin{equation}
	\hat{\pi} = \begin{bmatrix}
		\pi_1 &  & 0\\
		& \ddots &\\
		0 &  & \pi_{N_s}
	\end{bmatrix}.
\end{equation}
Rewriting \cref{eq:matr_form} in an equivalent form gives
\begin{equation}
	\left( \hat{\pi}^{-1/2} \matr{A}(\vb k) \hat{\pi}^{1/2} \right) \left( \hat{\pi}^{-1/2} \vb*{p}(\vb k) \right) =
	-\lambda(\vb k) \left( \hat{\pi}^{-1/2} \vb*{p}(\vb k) \right) .
\end{equation}
Using the definition $A_{\alpha\beta}(\vb k)=w_{\beta\alpha}(\vb
k)-\delta_{\alpha\beta}w_\alpha$ (\cref{eq:Matrix_A_elements_specific}),
the rescaled matrix is
\begin{equation}
	\overline{A}_{\alpha \beta}(\vb k) = \overline{w}_{\beta \alpha}(\vb k) - \delta_{\alpha \beta}\, w_{\alpha}
\end{equation}
and, with the rescaled probability (concentration) vector
$\overline{\vb*{p}}(\vb k) \equiv \hat{\pi}^{-1/2}\vb*{p}(\vb k)$,
\begin{equation}
	\overline{\matr{A}}(\vb k)\,\overline{\vb*{p}}(\vb k) = - \lambda(\vb k)\, \overline{\vb*{p}}(\vb k) .
\end{equation}
By \cref{eq:wbar_hermitian} and the reality of $w_\alpha$,
\begin{equation}
	\overline{A}_{\alpha\beta}(\vb k)^{*}
	= \overline{w}_{\beta\alpha}(\vb k)^{*} - \delta_{\alpha\beta}\,w_\alpha
	= \overline{w}_{\alpha\beta}(\vb k) - \delta_{\alpha\beta}\,w_\alpha
	= \overline{A}_{\beta\alpha}(\vb k),
	\label{eq:Abar_hermitian}
\end{equation}
so the rescaled matrix $\overline{\matr A}(\vb k)$ is Hermitian for every
$\vb k$ ($\matr A(\vb k)$ itself is generally complex for $\vb k\ne\vb 0$).

Both matrices $\matr{A}(\vb k)$ and
$\overline{\matr{A}}(\vb k)$ have the same eigenvalues but different
eigenvectors, $\overline{\vb*{p}}(\vb k) = \hat{\pi}^{-1/2}\vb*{p}(\vb k)$.

As just shown, the transition-rate matrix $\matr{A}(\vb k)$ can be made
Hermitian, for every $\vb k$, by the same $\vb k$-independent similarity
transformation built from the equilibrium occupation probabilities. The same
construction, expressed through jump-time ratios (related to the
equilibrium occupation probabilities by detailed balance), was already used by Kutner and Sosnowska~\cite{kutner1977} to
Hermitize the analogous multi-sublattice transition-rate matrix.

\section{Physical origin of the non-hydrodynamic eigenvalues}
\label{app:relaxation-spectrum}

Ishioka and Koiwa~\cite{ishioka85} state that all other roots $\lambda_\sigma(\vb k)$, $\sigma\ge2$, of the characteristic equation are strictly positive, even at $\vb k=\vb 0$, and represent the rates of local relaxation of probability among the basis sites.
The same statement appears in other literature~\cite{sasom2026}, again without a proof.
As discussed in \cref{sec:IK_method}, the positivity had been proved earlier by Kutner and Sosnowska~\cite{kutner1977} for the same class of transition-rate matrices.
The self-contained derivation given here is cast directly in the notation of this paper.
It additionally derives why the non-zero eigenvalues $\lambda_\sigma(\vb 0)$ physically describe local relaxation rates between the various basis sites.

As shown in \cref{app:symmetrization}, the transition-rate matrix
can be made Hermitian implying that it has exactly $N_s$ real eigenvalues
(see \cref{subsec:matrix-properties}).
Due to the law of particle
conservation, the transition-rate matrix is degenerate at $\vb k=\vb 0$.
Hence, one of its eigenvalues must vanish, $\lambda_1(\vb 0)=0$.
This eigenvalue describes long-range diffusive transport, while the remaining
eigenvalues are positive at $\vb k=\vb 0$ and describe the exponential
relaxation of the other modes associated with local relaxation between
the various basis sites.
This appendix justifies this statement and, as
a corollary, proves the strict positivity postulated in
\cref{sec:IK_method}.

\paragraph{The $\vb k=\vb 0$ matrix generates a position-independent process}
Summing the master equation, \cref{eq:master}, over all cells $\vb l$ and
defining the
cell-averaged occupation at basis site $\alpha$,
$Q_\alpha(t)\equiv\sum_{\vb l}P_\alpha(\vb l,t)$,
gives immediately

\begin{equation}
  \dot Q_\alpha = \sum_\beta A_{\alpha\beta}(\vb 0)\,Q_\beta .
  \label{eq:Q}
\end{equation}

Setting $\vb k=\vb 0$ removes the phase factor $\exp(-i\vb k\cdot\vb h_{\beta\alpha})$
from the definition of $\mathbf A(\vb k)$,
\cref{eq:Matrix_A_elements_specific}, leaving

\begin{equation}
A_{\alpha\beta}(\vb 0) = -w_\alpha\delta_{\alpha\beta} + w_{\beta\alpha}(\vb 0),
\qquad
w_{\beta\alpha}(\vb 0) \equiv \sum_{\vb h_{\beta\alpha}} W_{\beta\alpha}(\vb h_{\beta\alpha}),
\label{eq:A0}
\end{equation}
i.e.\ every jump out of a $\beta$-site is counted without any phase factor
no matter which unit cell it ends up in.

In other words, $\mathbf A(\vb 0)$ carries no information about the
particle's position at all. It generates the reduced dynamics of
$Q_\alpha(t)$, the probability of occupying a basis site
$\alpha=1,\dots,N_s$ \emph{regardless of which unit cell that site is in}.
Because a spatially uniform perturbation with $\vb k=\vb 0$ carries no
concentration gradient, its relaxation cannot involve any net transport
between cells. The only physics available to $\mathbf A(\vb 0)$ is
therefore the redistribution of probability among the different
basis sites within a cell, occurring identically everywhere. This
intra-cell process is what its spectrum describes as ``local'' relaxation.

\paragraph{$\mathbf A(\vb 0)$ is an ordinary rate matrix}
\cref{eq:Q} is an ordinary master equation on
$N_s$ discrete states if $\mathbf A(\vb 0)$ has the two properties
of any legitimate set of transition rates.
The off-diagonal entries are non-negative, and the columns sum to zero, so that the total
probability $\sum_\alpha Q_\alpha$ is conserved. The first property is immediate,
since $w_{\beta\alpha}(\vb 0)$ is a sum of non-negative jump rates. The
second follows from the definition of the escape rate
(\cref{eq:total_outgoing_rate_w_alpha})

\begin{equation}
\sum_\alpha A_{\alpha\beta}(\vb 0)
= -w_\beta + \sum_\alpha w_{\beta\alpha}(\vb 0)
= -w_\beta + w_\beta = 0\,,
\end{equation}

\noindent{which is simply the $\vb k=\vb 0$ case of the general sum rule
\cref{eq:constraint} already used in the main text to identify the left
null eigenvector $\mathbf 1^T$.}

\paragraph{Spectrum of a closed, finite-state relaxation process}
$\mathbf A(\vb 0)$'s transition network is \emph{irreducible}, that is, any site
type can eventually be reached from any other through some sequence of
allowed jumps, which holds here because the crystal is connected. Together
with the two properties established above (non-negative off-diagonal
entries and zero column sums), irreducibility satisfies the conditions
of the Perron--Frobenius theorem for such
matrices~\cite{HornJohnson2013}.
The theorem gives two statements.

\begin{enumerate}
\item[(i)] the stationary state is unique, since the eigenvalue $0$ of
$\mathbf A(\vb 0)$ occurs only once, with a strictly positive eigenvector.
This is precisely the equilibrium occupation vector $\boldsymbol\pi$
already introduced in the main text, $\mathbf A(\vb 0)\boldsymbol\pi=\vb 0$;
\item[(ii)] every other mode decays, since all remaining eigenvalues of
$\mathbf A(\vb 0)$ have strictly negative real part.
\end{enumerate}

Since $\mathbf A(\vb 0)\,p_\sigma=-\lambda_\sigma(\vb 0)\,p_\sigma$, statement
(ii) is exactly $\lambda_\sigma(\vb 0)>0$ for $\sigma=2,\dots,N_s$,
recovering, as a byproduct, the positivity asserted without proof in
\cref{sec:IK_method} (Eq.~(9) of Ref.~\cite{ishioka85}). Kutner and
Sosnowska~\cite{kutner1977} reach the stronger statement
$\lambda_\sigma(\vb k)\ge0$ for \emph{every} $\vb k$, not only $\vb k=\vb 0$,
by a different route.
Boundedness of probability, $|\tilde P_\alpha(\vb k,t)|\le1$ for all $t$, forbids a growing exponential in the eigenmode expansion
\cref{eq:general_solution}.
This rules out $\lambda_\sigma(\vb k)<0$ without invoking the Perron--Frobenius theorem.

Statement (ii) also justifies the physical interpretation announced above. Because $\mathbf A(\vb 0)$ generates the closed process
$Q_\alpha(t)$ of \cref{eq:Q}, an arbitrary initial imbalance in how the
particle is distributed among the $N_s$ basis sites relaxes toward
equilibrium as

\begin{equation}
Q_\alpha(t) - \pi_\alpha
= \sum_{\sigma=2}^{N_s} c_\sigma\, p_{\sigma,\alpha}(\vb 0)\,
  e^{-\lambda_\sigma(\vb 0)\,t},
\end{equation}
with the coefficients $c_\sigma$ fixed by the initial condition. Since
$Q_\alpha(t)$ carries no spatial information, the rates
$\lambda_\sigma(\vb 0)$, $\sigma\ge2$, describe only the
redistribution of probability \emph{among basis sites within a cell}.
Transport between cells is invisible to $Q_\alpha(t)$ by construction. This is exactly the ``local relaxation''
identified only qualitatively in Ref.~\cite{ishioka85}.

\paragraph{Why the interpretation survives for small $\vb k\ne\vb 0$}
The argument above is exact only at $\vb k=\vb 0$. Away from this point, $\lambda_\sigma(\vb k)$ mixes local relaxation with a small amount of transport. Kutner and Sosnowska~\cite{kutner1977} noted a related continuity property of the eigenvalue branch, obtained from holomorphic-function theory (property 3 of their Section 3).

The picture extends to small $\lVert\vb k\rVert$ by continuity. The matrix $\mathbf A(\vb k)$ depends analytically on $\vb k$ through the phase factors $\exp(-i\vb k\cdot\vb h_{\beta\alpha})$, so every $\lambda_\sigma(\vb k)$ is a continuous function of $\vb k$. At $\vb k=\vb 0$ the eigenvalue $0$ is simple and separated from the rest of the spectrum by the finite gap $\delta\equiv\min_{\sigma\ge2}\lambda_\sigma(\vb 0)>0$. Hence a radius $\rho>0$ exists such that $|\lambda_\sigma(\vb k)-\lambda_\sigma(\vb 0)|<\delta/2$ for all $\sigma$ whenever $\lVert\vb k\rVert<\rho$. Within this radius $\lambda_1(\vb k)<\delta/2$, while $\lambda_\sigma(\vb k)>\delta/2$ for every $\sigma\ge2$, so the two groups cannot touch. The same argument keeps a non-degenerate energy level in quantum mechanics from crossing its neighbors under a small perturbation.

The branch $\lambda_1(\vb k)$ is the slow diffusive mode of \cref{eq:LambdaDij}, of order $O(k^2)$. The other $N_s-1$ branches stay strictly positive and describe fast local relaxation. This separation of scales allows the two kinds of modes to be treated independently throughout the paper.

\section{Denominator of the diffusion tensor as the product of non-zero eigenvalues}
\label{app:B-lemma}
This appendix shows that the denominator $\det\matr B$ in \cref{eq:Dij} equals, up to a sign, the product of the non-zero eigenvalues $\prod_{\sigma=2}^{N_s}\lambda_\sigma(\vb 0)$, and that it does not depend on which row of $\matr A(\vb 0)$ is replaced by ones.
The proof uses the left null vector $\mathbf 1^{\mathsf T}$ (\cref{eq:constraint}) and the right null vector $\boldsymbol\pi$ of $\matr A(\vb 0)$.
It replaces the row-reduction argument of Ishioka and Koiwa~\cite{ishioka85}.

\paragraph{Adjugate of the rate matrix at $\vb k=\vb 0$}
At $\vb k=\vb 0$ the matrix $\matr A(\vb 0)$ has a simple zero eigenvalue, so its rank is $N_s-1$.
The adjugate satisfies
$\matr A(\vb 0)\operatorname{adj}[\matr A(\vb 0)]=\det[\matr A(\vb 0)]\,\mathbf I=\mathbf 0$
(Laplace expansion of the determinant).
Every column of the adjugate is therefore a null vector of $\matr A(\vb 0)$ and
is proportional to the stationary distribution $\boldsymbol\pi$.
In the same way $\operatorname{adj}[\matr A(\vb 0)]\matr A(\vb 0)=\mathbf 0$
shows that every row is proportional to $\mathbf 1^{\mathsf T}$, which expresses
conservation of probability.
Hence
\begin{equation}
	\operatorname{adj}[\matr A(\vb 0)] = c\,\boldsymbol\pi\,\mathbf 1^{\mathsf T} .
	\label{eq:adj-A0}
\end{equation}
The constant $c$ follows from the trace.
The trace of the adjugate is the sum of the principal minors of order $N_s-1$.
Each minor is the product of all eigenvalues except one, and only the minor that omits the zero eigenvalue survives, so
\begin{equation}
	\operatorname{tr}\operatorname{adj}[\matr A(\vb 0)] = \prod_{i=2}^{N_s}\mu_i = (-1)^{N_s-1}\prod_{\sigma=2}^{N_s}\lambda_\sigma(\vb 0) ,
	\label{eq:trace-eigs}
\end{equation}
where $\mu_i=-\lambda_i(\vb 0)$ are the non-zero eigenvalues of $\matr A(\vb 0)$.
On the other hand, \cref{eq:adj-A0} gives $\operatorname{tr}\operatorname{adj}[\matr A(\vb 0)]=c\,\mathbf 1^{\mathsf T}\boldsymbol\pi=c$ because $\sum_\alpha\pi_\alpha=1$.
Therefore $c=(-1)^{N_s-1}\prod_{\sigma=2}^{N_s}\lambda_\sigma(\vb 0)$.

\paragraph{Value of $\det\matr B$}
The matrix $\matr B$ is obtained from $\matr A(\vb 0)$ by replacing an arbitrary row $\gamma$ with ones.
Deleting row $\gamma$ removes exactly the replaced entries.
The cofactors $C_{\gamma\beta}$ of $\matr B$ along this row therefore coincide with those of $\matr A(\vb 0)$, and they form the column $\gamma$ of the adjugate, $\operatorname{adj}(\cdot)_{\beta\gamma}=C_{\gamma\beta}$.
Expanding $\det\matr B$ along row $\gamma$ gives
\begin{equation}
	\det\matr B=\sum_{\beta=1}^{N_s}C_{\gamma\beta}
	=\sum_{\beta=1}^{N_s}\operatorname{adj}[\matr A(\vb 0)]_{\beta\gamma}
	=c\sum_{\beta=1}^{N_s}\pi_\beta
	=(-1)^{N_s-1}\prod_{\sigma=2}^{N_s}\lambda_\sigma(\vb 0) .
	\label{eq:B-lemma}
\end{equation}
Every column of $\boldsymbol\pi\,\mathbf 1^{\mathsf T}$ equals $\boldsymbol\pi$, so the result does not depend on $\gamma$.
This is the property used by Ishioka and Koiwa~\cite{ishioka85} without an explicit derivation.
Substituting \cref{eq:B-lemma} into \cref{eq:_Dij} yields \cref{eq:Dij}.

\section{Projected master equation}
\label{app:projected_master}
This appendix derives the master equation for the plane occupation probabilities that underlies the coarse-graining of the three-dimensional problem onto an effective one-dimensional network.
Summing \cref{eq:master} over $l_2,l_3$ at fixed $l_1$ and using \cref{eq:planar-prob} gives the loss term $W_\alpha P_\alpha(l_1,t)$, since $W_\alpha$ does not depend on $\vb l$.
In the gain term, the sum over all in-plane positions is invariant under the shift $l_2\to l_2+\Delta l_2$, $l_3\to l_3+\Delta l_3$, so that
\begin{equation}
    \sum_{l_2,l_3}
    P_\beta(l_1+\Delta l_1, l_2+\Delta l_2,l_3+\Delta l_3,t)
    =
    P_\beta(l_1+\Delta l_1,t).
\end{equation}
The projected equation therefore reads
\begin{equation}
    \frac{d}{dt} P_\alpha(l_1,t)
    =
    \sum_{\beta,\Delta \vb{l}}
    W(\beta \to \alpha;\Delta \vb{l})
    P_\beta(l_1+\Delta l_1,t)
    -
    W_\alpha P_\alpha(l_1,t).
    \label{eq:projected-master-raw}
\end{equation}

The dynamics depends on the jump rates only through their distribution in $\Delta l_1$. This suggests the effective plane-to-plane transition rates
\begin{equation}
    w_{\beta\to\alpha}(\Delta l_1)
    =
    \sum_{\Delta l_2,\Delta l_3}
    W(\beta \to \alpha;\Delta \vb{l}),
    \label{eq:plane-rates}
\end{equation}
the total rate of jumps from site $\beta$ to site $\alpha$ that shift the plane index by $\Delta l_1$.
In terms of these rates, \cref{eq:projected-master-raw} becomes
\begin{equation}
    \frac{d}{dt} P_\alpha(l_1,t)
    =
    \sum_{\beta,\Delta l_1}
    w_{\beta\to\alpha}(\Delta l_1)
    P_\beta(l_1+\Delta l_1,t)
    -
    W_\alpha P_\alpha(l_1,t).
    \label{eq:projected-master}
\end{equation}
The escape rate $W_\alpha=\sum_{\beta,\Delta l_1}w_{\alpha\to\beta}(\Delta l_1)$ is unchanged by the projection.
\Cref{eq:projected-master} describes a one-dimensional Markov process along $l_1$, over basis sites $\alpha$.

\section{Second derivative along a reciprocal-lattice direction}
\label{app:gradient}
This appendix derives the second derivative of a function of the wavevector along the direction normal to a crystal plane family $(hkl)$, and the factor $d_{hkl}^2$ that converts the derivative with respect to the Miller-index-built phase $\theta$ into the derivative along the unit vector $\hat{\boldsymbol\xi}$.
The diffusion coefficient can be evaluated along the direction perpendicular to the crystal plane family $(hkl)$.
This direction is given by the reciprocal lattice vector $\vb{g} = \sum_i m_i \vb{b}_i$, where $\vb{b}_1,\vb{b}_2,\vb{b}_3$ are the reciprocal lattice vectors dual to the primitive basis $\vb{a}_1,\vb{a}_2,\vb{a}_3$, defined as
\begin{equation}
	\begin{aligned}
		\vb{b}_1 &= \frac{\vb{a}_2 \times \vb{a}_3}{V} \\
		\vb{b}_2 &= \frac{\vb{a}_3 \times \vb{a}_1}{V} \\
		\vb{b}_3 &= \frac{\vb{a}_1 \times \vb{a}_2}{V}
	\end{aligned}
	\label{eq:reciprocal_vectors}
\end{equation}
so that $\vb{a}_{\alpha} \cdot \vb{b}_{\beta} = \delta_{\alpha \beta}$.
The parametric equation of a straight line through the origin in
reciprocal space reads $\vb{k} = t\,\hat{\boldsymbol\xi}$, where
$\hat{\boldsymbol\xi} \equiv \vb{g}/\lVert\vb{g}\rVert$ is the unit vector
along the transport direction.
The function $\varphi(t)\equiv\Phi(\vb{k}(t))$ is the value of a scalar function $\Phi(\vb{k})$ along an arbitrary curve $\vb{k} = \vb{k}(t)$.
Its total derivative with respect to the parameter $t$ is
\begin{equation}
	\frac{ d \varphi(t) }{dt} = \left( \left[ \frac{ d \vb{k} }{dt} \right]^T \cdot \nabla \right) \Phi
\end{equation}

The notation $\left[\dots\right]^T$ denotes the multiplication of a row vector by the column vector $\nabla \Phi$.
For a straight line,
\begin{equation}
	\frac{ d \varphi(t) }{dt} = \left( \hat{\boldsymbol\xi}^T \cdot \nabla \right) \Phi
\end{equation}

In the same way, the second derivative is
\begin{equation}
	\begin{aligned}
		\frac{ d^2 \varphi(t) }{dt^2} &= \left( \hat{\boldsymbol\xi}^T \cdot \nabla \right)^{2} \Phi \\
		&= \hat{\boldsymbol\xi}^T \left( \nabla \nabla^T \Phi \right) \hat{\boldsymbol\xi}
	\end{aligned}
\end{equation}
Since $\vb{g}$ is normal to the $(hkl)$ crystal planes, its length equals the inverse of the distance between the planes of the family, $d_{hkl} = 1/\lVert \vb{g} \rVert$.

It is more convenient to parametrize the same line by the unnormalized vector $\vb{g}$, which is built directly from the integer Miller indices.
With $\vb{k} = \theta\,\vb{g}$ the dimensionless phase $\theta$ is related to $t$ by $t = \theta \lVert \vb{g} \rVert$, so that $d\theta/dt = 1/\lVert \vb{g} \rVert$.
The function on the same line in this parametrization is $\psi(\theta)\equiv\Phi(\theta\vb{g})$, and $\varphi(t)=\psi(\theta(t))$.
Since $\theta$ is a linear function of $t$, the chain rule gives
\begin{equation}
	\frac{d^2\varphi}{dt^2} = \left(\frac{d\theta}{dt}\right)^{2}\frac{d^2\psi}{d\theta^2} = d_{hkl}^2\,\frac{d^2\psi}{d\theta^2}.
\end{equation}
Applying these considerations to the diffusion coefficient gives
\begin{equation}
	D_{\xi \xi} = - \frac{1}{2} d_{hkl}^2 \left[ \frac{d^2}{d\theta^2} \det(\mathbf{A}(\theta)) \right]_{\theta=0} / \det(\mathbf{B})
\end{equation}

\section{Assembly of the diffusion tensor from directional coefficients}
\label{app:tensor-assembly}
The code evaluates the coefficient $D_{\xi\xi}=\hat n_\xi^{T}\,\mathbf{D}\,\hat n_\xi$ along a chosen direction $\hat n_\xi$.
This appendix describes how the full tensor $\mathbf D$ follows from coefficients obtained along several directions.

\paragraph{Principal axes fixed by symmetry}
Let $\hat n_\xi$, $\hat n_\eta$ and $\hat n_\mu$ be mutually orthogonal principal axes of $\mathbf{D}$, as is the case when the symmetry of the crystal fixes them.
The tensor $\mathbf{D}^{\prime}$ in this rotated frame is diagonal with the three diffusion coefficients $D_{\xi\xi}$, $D_{\eta\eta}$ and $D_{\mu\mu}$.
Rotating back to Cartesian coordinates gives
$\mathbf{D}_{\text{cart}} = \mathbf{O}\,\mathbf{D}^{\prime}\,\mathbf{O}^T$, where $\mathbf{O}=[\hat n_\xi\mid\hat n_\eta\mid\hat n_\mu]$ is an orthogonal matrix with $\mathbf{O}^T\mathbf{O}=\mathbf I$.
Componentwise,
\begin{equation}
D_{ij} = D_{\xi\xi}\,n_{\xi,i}n_{\xi,j} + D_{\eta\eta}\,n_{\eta,i}n_{\eta,j} + D_{\mu\mu}\,n_{\mu,i}n_{\mu,j}.
\end{equation}

\paragraph{Monoclinic and triclinic crystals}
In these crystals the directions of the principal axes are fixed by no symmetry, and $\mathbf{D}$ is generally non-diagonal in a frame chosen a priori.
The independent components of the symmetric tensor then follow from the coefficients $D(\hat n_k)=\hat n_k^{T}\mathbf{D}\,\hat n_k$ computed for directions $\hat n_k$ for which the matrices $\hat n_k\hat n_k^{T}$ are linearly independent.
The number of directions equals the number of independent components, which is 1 for cubic, 2 for tetragonal, hexagonal and trigonal, 3 for orthorhombic, 4 for monoclinic and 6 for triclinic crystals.
Diagonalization of the resulting tensor gives the principal axes and the principal coefficients.

\section{Cross-check of the hcp vacancy example}
\label{app:hcp-vacancy-check}
This appendix gives two derivations of the diffusion coefficients of the hcp vacancy example (\cref{sec:example-hcp-vacancy}) that do not use the determinant formula.
The first, a Green-function solution for the chain of basal planes, gives $D_{33}$.
The second, based on the Einstein--Smoluchowski equation with residence times, gives $D_{33}$ and $D_{11}$.
Both are independent of the algorithm of \textit{SymDCT} and serve as a cross-check.

The master equation for interplanar jumps between basal planes describes a classical chain of planes.
\begin{equation}
	\frac{dP_n(t)}{dt} = 3 W_a\left[P_{n-1}(t) + P_{n+1}(t) - 2P_n(t)\right],
	\label{eq:master-1d-c}
\end{equation}
where $P_n(t)$ is the probability of finding a vacancy in the $n$-th basal plane
at time $t$.
This equation for the one-dimensional Green function along the $c$-axis can be
solved analytically using the Fourier transform,
\begin{equation}
	\tilde{P}(\gamma,t) = \sum_{n} P_n(t) e^{-i\gamma n},
\end{equation}
where $\gamma$ is defined as $\gamma = k_z c/2$.
In Fourier space, \cref{eq:master-1d-c} reads
\begin{equation}
	\frac{d\tilde{P}(\gamma,t)}{dt} = 6 W_a(\cos\gamma - 1)\tilde{P}(\gamma,t),
\end{equation}
which has a simple solution
\begin{equation}
	\tilde{P}(\gamma,t) = \tilde{P}(\gamma,0) e^{6 W_a(\cos\gamma - 1)t},
\end{equation}
with initial condition $P_n(0) = \delta_{n,0}$.
The relaxation rate $6W_a(1-\cos\gamma)$ vanishes at $\gamma=0$ and is largest at $\gamma=\pi$.

The inverse Fourier transform gives the solution in real
space,
\begin{equation}
	P_n(t) = e^{-6W_at}I_n(6W_at),
\end{equation}
where $I_n$ is the modified Bessel function of the first kind.
The second moment of this distribution is $\langle n^2\rangle=\sum_n n^2P_n(t)=6W_at$.
With the plane spacing $c/2$, the relation $(c/2)^2\langle n^2\rangle=2D_{33}t$ gives $D_{33}=3(c/2)^2W_a$.

Using the Einstein--Smoluchowski equation, both diffusion coefficients can be
expressed in terms of the residence times.
A vacancy performs uncorrelated jumps, so the equation takes the form $D = \sum_j l_j^2/\tau_j$.
Here $\tau_j$ is the residence time, the mean waiting time for a jump in channel $j$, the sum runs over the channels in the positive direction, and $l_j$ is the projection of the jump on the transport direction.
Diffusion along the $c$-axis is a series of consecutive jumps between
basal planes.
Three jumps with a transition rate $W_a$ to the adjacent plane above result
in a residence time $\tau_{pl} = 1/(3W_a)$ and, by symmetry, the same for the
plane below.
Therefore, the diffusion coefficient along the $c$-axis is
\begin{equation}
	D_{33} = \frac{(c/2)^2}{\tau_{pl}} = 3(c/2)^2 W_a,
\end{equation}
in agreement with the second moment above and with \cref{eq:example-hcp-vac-D33}.

Similarly, diffusion along the $a$-axis is a sequence of jumps between
adjacent $(2\bar{1}\bar{1}0)$-planes separated by $a/2$.
A vacancy in a given plane can reach the next plane by two channels.
Two jumps within the basal plane with the transition rate $W_b$ give the
residence time $\tau_b = 1/(2W_b)$.
Two jumps between adjacent basal planes with the rate $W_a$ give
$\tau_a = 1/(2W_a)$.
The two channels act simultaneously, so the probability $S(t)$ of no jump
to the next plane obeys $dS/dt = -(1/\tau_a + 1/\tau_b)\,S$.
Its solution $S(t) = \exp[-(1/\tau_a + 1/\tau_b)\,t]$ shows that the rates add,
$1/\tau_1 = 1/\tau_a + 1/\tau_b = 2(W_a + W_b)$.

In addition, the in-plane jump along $\pm a$ with the rate $W_b$ ends two
planes away, with the residence time $\tau_2 = 1/W_b$.
This jump makes the process more than a sequential chain of jumps
between neighboring planes.
The Einstein--Smoluchowski equation for uncorrelated jumps takes it into
account automatically.
As for the $c$-axis, the sum runs over the jump channels in the positive
direction, and $l_j$ is the projection of the jump on the $a$-axis ($a/2$ and
$a$, respectively).
Therefore
\begin{equation}
	D_{11} = \left(\frac{a}{2}\right)^2
	\left[ \frac{1}{\tau_a} + \frac{1}{\tau_b} \right] + \frac{a^2}{\tau_2}
	= 2\,(3W_b + W_a) \left(\frac{a}{2}\right)^2 ,
\end{equation}
in agreement with \Cref{eq:example-hcp-vac-D11}.

%% Removed: the two-site appendix is replaced by the hcp example.
%% The old text is kept in appendices/appendix_two-site-reduction_unused.tex
%\section{Two-site verification of the reduction rule}
%\label{app:two-site-reduction}
%\input{./appendices/appendix_two-site-reduction_unused}

\section*{Declaration of generative AI and AI-assisted technologies in the writing process}
During the preparation of this work the author used Claude (Anthropic; several model versions between 2025 and 2026).
The tool served to edit and shorten the text, to draft alternative wordings of passages and appendices, to check derivations and the consistency of notation, cross-references and equations, and to assist with the development of the code.
After using this tool, the author reviewed and edited the content as needed and takes full responsibility for the content of the publication.

%% References
%%
%% Following citation commands can be used in the body text:
%% Usage of \cite is as follows:
%%   \cite{key}         ==>>  [#]
%%   \cite[chap. 2]{key} ==>> [#, chap. 2]
%%

%% References with bibTeX database:

\bibliographystyle{elsarticle-num}
\bibliography{Diffusion/Diffusion}

%% Authors are advised to submit their bibtex database files. They are
%% requested to list a bibtex style file in the manuscript if they do
%% not want to use elsarticle-num.bst.

%% References without bibTeX database:

% \begin{thebibliography}{00}

%% \bibitem must have the following form:
%%   \bibitem{key}...
%%

% \bibitem{}

% \end{thebibliography}

\end{document}